\documentclass[11pt]{article}

\usepackage{geometry}
\usepackage[labelfont=bf]{caption}
\usepackage{amsmath}           % among many other things, includes \boldsymbol
\usepackage{amsfonts}          % For rendering AMS fonts properly in PDF
\usepackage{amssymb}           % AMS symbols
\usepackage{amsthm}            % AMS theorem environments

\usepackage{accents}           % for accents of any sort, e.g., letters on top of letters in Math Mode
\usepackage{array}             % for better arrays (e.g., matrices) in Math Mode

\usepackage[T1]{fontenc}       % 8 bit font encoding: includes all accents
\usepackage{bm}                % alternative to \boldsymbol provided by package amsmath
\usepackage{bbm}               % alternative to \mathbb;  usage: \mathbbm{}
\usepackage[mathscr]{eucal}    % alternative to \mathcal; usage: \mathscr{}
\usepackage{xcolor}            % for text in colour
\usepackage{verbatim}          % environment for commenting out blocks of text
\usepackage{dsfont}            % Extended mathbb equivalent font
\usepackage{natbib}            % \citet for text citations and \citep for parenthetical citations
\usepackage[polutonikogreek,english]{babel}

\usepackage{stmaryrd}

\usepackage{booktabs}          % for much better looking tables
\usepackage{paralist}          % very flexible & customisable lists (e.g., enumerate/itemize, etc.)
\usepackage{subfig}            % to include more than one captioned figure/table in a single float
\usepackage{graphicx}          % optional arguments to the \includegraphics command
\usepackage[percent]{overpic}

\usepackage{hyperref}

\usepackage{lineno}            % \linenumbers numbers all text;
\theoremstyle{definition} 
\theoremstyle{definition} 

\let\oldsqrt\sqrt
\def\sqrt{\mathpalette\DHLhksqrt}
\def\DHLhksqrt#1#2{%
\setbox0=\hbox{$#1\oldsqrt{#2\,}$}\dimen0=\ht0
\advance\dimen0-0.2\ht0
\setbox2=\hbox{\vrule height\ht0 depth -\dimen0}%
{\box0\lower0.4pt\box2}}

\newlength{\dhatheight}

\providecommand{\bs}[1]{\boldsymbol{#1}}

\providecommand{\mathbbs}[1]{{\scriptstyle{\mathbb{#1}}}}

\providecommand{\mathrms}[1]{{\scriptstyle{\mathrm{#1}}}}

\providecommand{\obj}[2]{{\frac{\mathrm{D}^{#1}}{\mathrm{D}t}\!\left[{#2}\right]}}

\providecommand{\no}{{\,\cdot\,}}

\usepackage{datetime}

\definecolor{green}{rgb}{0.0, 0.5, 0.0}

\theoremstyle{definition} \newtheorem{remark}{Remark}

\providecommand{\ta}{a}
\providecommand{\tb}{b}
\providecommand{\ty}{y}

\DeclareMathOperator{\tr}{tr}

\begin{document}

\begin{center}

{\LARGE\textbf{Covariant representation of corotational objective rates}}
%\footnote{\color{purple}Comment for PN: Following your suggestion, we no longer capitalise title and section headers.}}}

%\footnote{\color{green}PN's comment: Submit to Math. Mech. Complex Systems IF 4.6?} 

\bigskip

Meitham Amereh\textsuperscript{a}, Patrizio Neff\textsuperscript{b}, Salvatore Federico\textsuperscript{a,*}
%\footnote{\color{purple}Comment for PN: If it is not a problem for you, I would prefer to keep the convention that the principal investigator, and first author's supervisor, stays last; this for me does make a difference. Thanks! {\color{green}PN: OK}}
%\footnote{\color{green}PN's comment: Email of all authors {\color{purple} [DONE]} {\color{green}PN: OK}}

\bigskip

\small{\textsuperscript{a} Department of Mechanical and Manufacturing Engineering, The University of Calgary, Canada}
\\
mamereh@ucalgary.ca, salvatore.federico@ucalgary.ca

\smallskip

\small{\textsuperscript{b} Chair for Nonlinear Analysis and Modelling, Faculty of Mathematics, University of Duisburg-Essen, Germany
\\
patrizio.neff@uni-due.de

}

\smallskip

\small{\textsuperscript{*} corresponding author}

\bigskip

\yyyymmdddate\today

\end{center}

%\linenumbers

\begin{abstract}
The time rates of stress tensors play an important role in Continuum Mechanics, because they feature in the rate expression of constitutive equations. Objectivity, i.e., the invariance of a time rate under superposed rigid motions, is a fundamental requirement, and this is why objective rates were originally introduced. This work focusses on objective rates that obey a specific chain rule: for any scalar-valued isotropic function of a second-order tensor, its substantial derivative (or material derivative) and its objective rate must coincide. It can be shown that an objective rate satisfies this chain rule if, and only if, it is also corotational. %\footnote{\color{green}PN's comment: Is ``consistent'' equivalent to ``corotational''? Make a precise statement! {\color{purple}Comment for PN: Done. We also added a comment stating that any corotational rate satisfies a full chain rule for isotropic scalar-valued tensor functions \citep{neff2025natural}} {\color{green}PN: OK}}. 
These rates are often introduced without explicitly distinguishing which type of second-order tensor is being considered: covariant, contravariant or mixed. This can obscure the role of the metric tensor and lead to apparent inconsistencies among representations. Here, we examine a unified, fully covariant formulation of corotational objective rates by explicitly considering all four tensor types. Using the chain-rule requirement for scalar-valued isotropic functions, we derive the corresponding objective rates. We then impose that the rate of a symmetric tensor be symmetric and identify the skew-symmetric generator underlying the rate, which is therefore corotational. A key result is that a corotational objective rate of the metric tensor is identically null, which is not the case for all objective rates (for instance, the Lie derivative of the metric tensor is twice the deformation rate). Therefore, any corotational objective rate commutes with the operations of lowering and raising indices, and the metric tensor and its inverse provide the transformations between the corotational objective rates of tensors of different types. This development suggests to only use corotational rates for modelling purposes in Continuum Mechanics.

\end{abstract}

\section{Introduction}
%
%{\color{red}
%Suggestions made by PN:
%%
%\begin{enumerate}
%\item A clear exposition of what is new compared to Mayers. And an improved argument and explanation of Mayers (one comment in my corrections before)
%\item A clear statement of the full chain rule property for corotational rates and isotropic tensor functions proved by me in \citet{neff2025natural}.
%\item A strong conclusion section making the case that corotational rates should be used...
%\item The problematic use of general Lie derivatives in modelling.
%\end{enumerate}
%}
In finite-deformation continuum mechanics, time derivatives of tensor fields are fundamental to write rate-form constitutive equations. In an Eulerian description, however, the regular substantial time derivative (or material time derivative) of a tensor is generally \emph{not} invariant under a superposed time-dependent rigid motion, i.e., it is not \emph{objective}. This led to the development of \emph{objective tensor rates}, beginning with the pioneering contributions of \citet{zaremba1903forme}, \citet{jaumann1911geschlossenes} and \citet{hencky1929superpositionsgesetz}, and followed by those of \citet{oldroyd1950formulation}, \citet{truesdell1955hypo}, \citet{green1965general}, among many others. The non-uniqueness of objective rates has motivated the introduction of additional requirements for selecting rates that obey certain physical and mathematical requirements.

\citet{guo1963time} and subsequent works emphasised requirements such as objectivity, preservation of tensorial character, uniqueness, and consistency with the Prager-type condition \citep{prager1961elementary}. \citet{schiesse1998einige} further examined the chain rule for isotropic tensor functions, %\footnote{\color{green}PN's comment: He explained what?}
while \citet{meyers2000some} developed a systematic analysis of objective rates of symmetric Eulerian tensors.  \citet{meyers2000some} started by noting that all objective rates have the general form
\begin{linenomath}
\begin{align}
\label{eq:Meyers_intro}
\obj{\#}{\bs{\ta}} = \obj{}{\bs{\ta}} + \bs{\mathcal{L}} \, \bs{\ta} + \bs{\ta} \, \bs{\mathcal{R}},
\end{align}
\end{linenomath}
where $\dot{\bs{\ta}} \equiv \obj{}{\bs{\ta}} = [\mathrm{grad}\,\bs{\ta}] \, \bs{v} + \partial_t \bs{\ta}$ is the substantial derivative (or material derivative) of $\bs{\ta}$, and $\bs{\mathcal{L}}$ and $\bs{\mathcal{R}}$ are the \emph{left} and \emph{right} characterising tensors of the rate $\obj{\#}{\bs{\ta}}$. Then, they combined objectivity with the requirements that, for any scalar-valued isotropic tensor function $f = \widehat{f}(\bs{\ta})$ \citep[in the notation of][]{neff2024truesdell},
\begin{linenomath}
\begin{align}
\label{eq:objective_rate_condition_intro}
\obj{\#}{f \, \bs{i}} = \obj{}{f} \; \bs{i},
\end{align}
\end{linenomath}
where $\dot{f} \equiv \obj{}{f} = \langle \mathrm{grad}\,f \,|\, \bs{v} \rangle + \partial_t f$ is the substantial derivative (or material derivative) of $f$. Moreover, they required that the rate be zero for the identity tensor $\bs{i}$, and that the rate of a symmetric tensor $\bs{\ta}$ remain symmetric. The requirement~\eqref{eq:objective_rate_condition_intro} is a natural one, because a scalar-valued isotropic function is already objective. We shall explain this in more detail in Section~\ref{sec:corotational_objective_rates}.

Their analysis leads to the conclusion that the admissible objective rates satisfying these requirements are necessarily already \emph{corotational}, and their characterising left and right tensors are skew-symmetric. The most classical examples of corotational rates are those by Zaremba--Jaumann (for which the characterising skew-symmetric tensor is the vorticity or spin tensor, the skew-symmetric part of the velocity gradient) and Green-Naghdi \citep[for which the characterising skew-symmetric tensor is the so-called rigid spin tensor; see][]{bellini2015green}.

Corotational rates have been studied extensively. \citet{xiao1997logarithmic, xiao1998objective} established a general framework for objective corotational rates and their characterising spin tensors. Their earlier work identified the special role of the logarithmic strain and logarithmic spin, for which the corotational rate of the logarithmic strain $\log\bs{V}$ coincides with the (mixed) deformation rate (or stretching) $\bs{\mathfrak{d}}$  (the symmetric part of the velocity gradient $\bs{l} = \mathrm{grad}\,\bs{v}$; see the definition in Section~\ref{sec:continuum_kinematics}), i.e.,
\begin{linenomath}
\begin{align}
\obj{\log}{\log\bs{V}} = \bs{\mathfrak{d}},
\end{align}
\end{linenomath}
where $\bs{V}$ is the left stretch tensor.
In contrast, non-corotational rates such as the \citet{oldroyd1950formulation} rates can reproduce the deformation rate for broad families of strain measures, illustrating the non-uniqueness of general objective rates \citep{bruhns2004non}. Further families of objective rates and spin tensors were developed by \citet{korobeynikov2008objective}%{\color{red}[MA: We can also extend and say that they constructed generalized work-conjugate stress-strain pairs and introduced a family of generalized objective strain tensors extending Hill's class]}
, while \citet{neff2025natural, neff2025hypo} recently examined additional structure-preserving requirements for corotational rates. In particular, \citet{neff2024truesdell, neff2025natural, neff2025hypo}
%\footnote{\color{green}PN's comment: Neff RG-slides, and \citet{neff2025hypo}; {\color{purple}[SF-MA: we now cite the JMPS paper \citet{neff2025hypo} and the RG-slides as \citet{neff2024truesdell}}}
 established a full tensorial chain rule for any corotational rate $\obj{\circ}{\no}$, in the sense that, for any isotropic constitutive tensor function $\bs{\sigma} =  \widehat{\vphantom{\rule{1pt}{6.5pt}}\smash{\widehat{\bs{\sigma}}}}(\bs{b}) = \widehat{\bs{\sigma}}(\log\bs{b})$,%\footnote{\color{green}PN's comment: Use widehat {\color{purple} [Comment for PN: Done, everywhere in the manuscript]}}
 %\footnote{\color{red} Comment for PN: I always distinguish the field (in this case, $\bs{\sigma}$) from the constitutive function (in this case, $\hat{\bs{\sigma}}$). Also, a function of $\bs{b}$ and a function of $\log\bs{b}$ are \emph{different}, so I need a different diacritic for $\hat{\bs{\sigma}}(\bs{b})$ and $\doublehat{\bs{\sigma}}(\log\bs{b})$. Please let me know if you are happy with the double hat for the function of $\log\bs{b}$.}
%
\begin{linenomath}
\begin{align}
\label{eq:Neff_chain_rule}
\obj{\circ}{\bs{\sigma}} = 
\left[ \frac{\partial \widehat{\bs{\sigma}}}{\partial(\log\bs{b})}(\log\bs{b}) \right] : \obj{\circ}{\log\bs{b}} = 
\left[ \frac{\partial \widehat{\bs{\sigma}}}{\partial(\log\bs{b})}(\log\bs{b}) \right] : 
       \frac{\partial \log\bs{b}}{\partial \bs{b}} : \obj{\circ}{\bs{b}},
\end{align}
\end{linenomath}
where $\bs{b} = \bs{F} \, \bs{F}^t = \bs{F} \, \bs{G}^{-1} \bs{F}^T \bs{g}$ is the left Cauchy--Green deformation tensor (in the definition taken as \emph{standard} by \citet{marsden1983mathematical}, in which $\bs{G}$ and $\bs{g}$ are the material and the spatial metric tensor, respectively), and $\log\bs{b} = \log(\bs{V}^2) = 2 \, \log\bs{V}$, where $\bs{V}$ is the left stretch tensor.

Objective rates are also closely related to geometric transport and Lie derivatives. The relationship between objective rates and geometric transformations has been discussed in the continuum-mechanics literature \citep{hughes1977some, marsden1983mathematical, federico2022truesdell, kolev2024objective, neff2024truesdell, neff2025natural, neff2025hypo}
%\footnote{\color{purple}[SF-MA: we now cite both \citet{neff2025natural} and \citet{neff2025hypo}, and the RG-slides as \citet{neff2024truesdell}}
 provided a detailed treatment of the relation between the Truesdell rate, transport theorems and Lie derivatives. \citet{hughes1977some} and \citet{marsden1983mathematical} elegantly showed that the Truesdell, Zaremba--Jaumann, and Oldroyd rates can be represented through Lie derivatives, while the Lie derivative itself arises naturally from transporting tensor fields along the motion. In the continuum-mechanics setting, this can be achieved by performing a pull-back to a reference configuration, taking a time derivative (i.e., a regular partial time derivative), and then a push-forward to the current configuration \citep{bonet2008nonlinear, federico2022truesdell}. The same can be done with corotational rates, except that the pull-back and push-forward operations are performed with \emph{orthogonal} tensors \citep{neff2025hypo}, which are \emph{non-integrable} in contrast with the deformation gradient, which is used in the Lie derivative and is integrable, since it is the tangent map (the differential) of the motion.

Despite this extensive literature, \emph{which type} of second-order tensor is being considered is often left implicit in rate formulations. It must be kept in mind that there are \emph{four} types of second-order tensor{\color{red}s}: with mixed ``up-down'' indices in the components $\ta^i{}_j$, with mixed ``down-up'' indices in the components $\ta_i{}^j$, with contravariant components $\ta^{ij}$, and with covariant components $\ta_{ij}$. These objects are, in general, \emph{distinct}, and belong to different tensor spaces and their component transformations, transposes, and contractions are consequently not interchangeable. However, tensors from these four different tensor spaces can be related when a metric structure is available, via the operations of lowering and raising indices performed with a metric tensor. Thus, a rate that has been derived for one representation cannot in general be transferred to another simply by treating all second-order tensors as matrices of the same type. However, there is a case in which this is possible: when that rate \emph{commutes} with the operations of lowering and raising indices, which happens when the rate of the metric tensor \emph{vanishes identically}. One of the results of this work is that \emph{corotational rates} do enjoy this commutativity: any corotational rate of the metric tensor vanishes identically.
%\footnote{\color{green}PN's comment: Is this already known? {\color{purple} Comment for PN: We believe that this is a novel result. We added this sentence to emphasise this in the introduction as well (it had already been done in the conclusion section}}

These observations motivate the present work. We formulate the scalar-chain-rule construction of objective rates for all four possible types of second-order tensors, within a unified tensorial framework. Following the work by \citet{meyers2000some}, we start from a general objective rate with independent left and right characterising tensors, we impose that it satisfies the chain-rule consistency condition~\eqref{eq:objective_rate_condition_intro}, and show that this is equivalent to the rate being corotational, for \emph{all} four types of second-order tensors. In turn, this implies that the left and right characterising tensors are skew-symmetric.

We first study the case of ``mixed up-down'' tensors (with components $\ta^i{}_j$) and then use the metric and its inverse to obtain the other three cases: ``mixed down-up'' ($\ta_i{}^j$), ``contravariant'' ($\ta^{ij}$) and ``covariant'' ($\ta_{ij}$). Also, imposing the natural preservation of symmetry, i.e., the objective rate of a symmetric tensor must remain symmetric, leads to showing that objective rates satisfying~\eqref{eq:objective_rate_condition_intro} are already corotational. Moreover, we show that \emph{any} corotational rate of the metric tensor vanishes identically, thereby implying the \emph{commutativity} of index lowering-raising and the corotational rate, which is \emph{not} the case for non-corotational rates, such as the Lie derivative. These results reinforce the advantages of corotational objective rates over other objective rate.

\section{Theoretical background}
This section introduces the tensorial concepts used in the remainder of the work. We first review the definition of dual space, in order to introduce covectors as the objects dual to vectors, and to distinguish between mixed tensors with the first leg being contravariant and the second being covariant (the standard linear maps of a vector space into itself), mixed tensors with the first leg being covariant and the second being contravariant (linear maps of the dual space into itself), contravariant tensors (linear maps of the dual space into its vector space), and covariant tensors (linear maps of the vector space into its dual space). Then, the metric tensor is introduced, along with its inverse and the operations of lowering and raising indices, i.e., transformations of a vector leg into a covector leg and viceversa. The crucial distinction between \emph{algebraic transpose} and \emph{metric transpose} is also introduced. These definitions provide the notation and mathematical setting used in the derivations that follow. Finally, we introduce some basic notation in continuum kinematics. Following the convention of \citet{marsden1983mathematical}, we use lowercase symbols and indices for spatial quantities and uppercase symbols and indices for material quantities. Exceptions will be the left and right characterising tensors $\bs{\mathcal{L}}$ and $\bs{\mathcal{R}}$ of \citet{meyers2000some} and the generic skew-symmetric tensor $\bs{\Omega}$.

\subsection{Dual spaces and the canonical isomorphism}
Let $\mathcal{V}$ be a real vector space. The associated \emph{dual space} is defined as $\mathcal{V}^\star = \mathrm{Hom}(\mathcal{V},\mathbb{R})$, i.e, it is the space of all linear functions mapping the vector space $\mathcal{V}$ into the real numbers $\mathbb{R}$. The elements of $\mathcal{V}^\star$ are called 
\emph{covectors} or \emph{linear forms} or \emph{one-forms}, and are scalar-valued linear functions on the vector space $\mathcal{V}$, i.e.,
\begin{linenomath}
\begin{align}
\bs{\pi} : \mathcal{V} \to \mathbb{R} : \quad \bs{v} \mapsto \bs{\pi}(\bs{v}).
\end{align}
\end{linenomath}
Covectors can also be referred to as \emph{linear functionals}, with the term ``functional'' understood in the linear algebraic sense, distinct from its usage in functional analysis.  

If $\mathcal{V}$ has dimension $n$ and we choose a basis $\{\bs{e}_i\}_{i=1}^n$, we can write, using linearity,
\begin{linenomath}
\begin{align}
\label{eq:vector-covector_contraction_w_basis}
\bs{\pi}(\bs{v}) = \bs{\pi}(v^i \, \bs{e}_i) = [\bs{\pi}(\bs{e}_i)] \, v^i = \pi_i \, v^i,
\end{align}
\end{linenomath}
where $\pi_i = \bs{\pi}(\bs{e}_i)$ is the $a$-th component of $\bs{\pi}$ and it is the value taken by $\bs{\pi}$ when evaluated on the basis vector $\bs{e}_i$. If we define the \emph{projections} as the covectors extracting the $a$-th component of a vector, i.e.,
\begin{linenomath}
\begin{align}
\label{eq:basis_covectors_def}
\bs{e}^i(\bs{v}) = v^i,
\end{align}
\end{linenomath}
we can re-write~\eqref{eq:vector-covector_contraction_w_basis} as
\begin{linenomath}
\begin{align}
\label{eq:vector-covector_contraction_w_basis-cobasis}
\bs{\pi}(\bs{v}) = \pi_i \, v^i = \pi_i \, \bs{e}^i(\bs{v}),
\end{align}
\end{linenomath}
and, since $\bs{v}$ is arbitrary, we have that the covectors $\bs{e}^i$ form a \emph{cobasis} $\{\bs{e}^i\}_{i=1}^n$ in which the covector $\bs{\pi}$ is represented as
\begin{linenomath}
\begin{align}
\label{eq:covector_representation}
\bs{\pi} = \pi_i \, \bs{e}^i.
\end{align}
\end{linenomath}
Note that the projections~\eqref{eq:basis_covectors_def} are such that
\begin{linenomath}
\begin{align}
\label{eq:basis_covectors_property}
\bs{e}^i(\bs{e}_j) = \delta^i{}_j.
\end{align}
\end{linenomath}

The dual of the dual space $\mathcal{V}^\star$ is called \emph{bidual} and denoted $\mathcal{V}^{\star\star}$. For a finite-dimensional space, the \emph{Theorem of the Canonical Isomorphism} implies that the bidual $\mathcal{V}^{\star\star}$ can be identified with the original vector space $\mathcal{V}$. A proof can be found, e.g., in \citet{Moschetti2014a}.

The theorem of the canonical isomorphism allows to write the action~\eqref{eq:vector-covector_contraction_w_basis} of a covector on a vector as the action of the same vector on the same covector, i.e., we have the symmetric relation
\begin{linenomath}
\begin{align}
\label{eq:duality_pairing}
\langle \bs{\pi} \,|\, \bs{v} \rangle = \bs{\pi}(\bs{v}) = \pi_i \, v^i = \bs{v}(\bs{\pi}) = \langle \bs{v} \,|\, \bs{\pi} \rangle,
\end{align}
\end{linenomath}
which we indicate with Dirac's bra-ket notation $\langle \no|\no \rangle$.

\subsection{Tensors}
A \emph{tensor} of order $r+s$ is a \emph{multilinear form}
\begin{align}
\label{eq:r-s_tensor}
\mathbbs{T} : \underbrace{\mathcal{V}^\star \times ... \times \mathcal{V}^\star}_{r \; \text{times}} \times 
              \underbrace{\mathcal{V} \times ... \times \mathcal{V}}_{s \; \text{times}} \to \mathbb{R}
            : (\bs{\pi}^1, ..., \bs{\pi}^r, \bs{v}_1, ..., \bs{v}_s) \mapsto 
   \mathbbs{T}(\bs{\pi}^1, ..., \bs{\pi}^r, \bs{v}_1, ..., \bs{v}_s)
\end{align}
i.e., it is linear in each argument separately. By choosing a basis $\{\bs{e}_i\}_{i=1}^n$ in $\mathcal{V}$ and its associated co-basis $\{\bs{e}^j\}_{j=1}^n$ in $\mathcal{V}^\star$, it is possible to show that the tensor~\eqref{eq:r-s_tensor} is expressed as the linear combination of tensor products
\begin{align}
\label{eq:r-s_tensor_representation}
\mathbbs{T} = \mathrms{T}^{i_1 ... i_r}{}_{j_1 ... j_s} \, 
              \bs{e}_{i_1} \otimes ... \otimes \bs{e}_{i_r} \otimes \bs{e}^{j_1} \otimes ... \otimes \bs{e}^{j_r},
\end{align}
where
\begin{align}
\label{eq:r-s_tensor_components}
\mathrms{T}^{i_1 ... i_r}{}_{j_1 ... j_s} =
\mathbbs{T}(\bs{e}^{i_1}, ..., \bs{e}^{i_r}, \bs{e}_{j_1}, ..., \bs{e}_{j_r})
\end{align}
are the components of $\mathbbs{T}$ in the chosen basis. We say that the tensor~\eqref{eq:r-s_tensor} has $r$ vector legs and $s$ covector legs: correspondingly, its components~\eqref{eq:r-s_tensor_components} have $r$ contravariant components and $s$ covariant components. Although the terms contravariant and covariant refer to the components of a tensor, and not to the tensor itself, with an accepted abuse of terminology, we shall say that the tensor~\eqref{eq:r-s_tensor} is $r$ times contravariant and $s$ times covariant.

The space of $r$ times contravariant and $s$ times covariant tensors is denoted $\mathcal{V}^r{}_s$, with the identifications
\begin{align}
\mathcal{V}{}^0_0 \equiv \mathbb{R}, 
\qquad 
\mathcal{V}{}^1_0 \equiv \mathcal{V}, 
\qquad 
\mathcal{V}{}^0_1 \equiv \mathcal{V}^\star.
\end{align}
The simplest non-trivial case beyond vectors and covectors is that of second-order tensors. Since a second-order tensor has two legs and there are two possibile types of legs, there are four types of second-order tensors:
\begin{linenomath}
\begin{subequations}
\label{eq:four_types_second-order_vector_spaces}
\begin{alignat}{7}
\label{eq:tensor_up-down_vector_spaces}
& \text{mixed ``up-down''} \quad
&& \bs{\ta}: \mathcal{V}^\star \times \mathcal{V}       & \to \mathbb{R}, \qquad
&  \bs{\ta} = \ta^i{}_j \, \bs{e}_i \otimes \bs{e}^j \in \mathcal{V}^1{}_1,
\\
\label{eq:tensor_down-up_vector_spaces}
&  \text{mixed ``down-up''} \quad
&& \bs{\ta}: \mathcal{V} \times \mathcal{V}^\star       & \to \mathbb{R}, \qquad
&  \bs{\ta} = \ta_i{}^j \, \bs{e}^i \otimes \bs{e}_j \in \mathcal{V}_1{}^1,
\\
\label{eq:tensor_contravariant_vector_spaces}
&  \text{contravariant} \quad
&& \bs{\ta}: \mathcal{V}^\star \times \mathcal{V}^\star & \to \mathbb{R}, \qquad
&  \bs{\ta} = \ta^{ij} \, \bs{e}_i \otimes \bs{e}_j \in \mathcal{V}{}^2_0,
\\
\label{eq:tensor_covariant_vector_spaces}
&  \text{covariant} \quad
&&\bs{\ta}: \mathcal{V} \times \mathcal{V}              & \to \mathbb{R}, \qquad
&  \bs{\ta} = \ta_{ij} \, \bs{e}^i \otimes \bs{e}^j \in \mathcal{V}{}^0_2.
\end{alignat}
\end{subequations}
\end{linenomath}
A second-order tensor $\bs{\ta}$ can always be interpreted as a linear map $\widetilde{\bs{\ta}}$ once one argument is fixed via dual pairing. This identification provides a direct correspondence between multilinear maps and linear maps acting on $\mathcal{V}$ and $\mathcal{V}^\star$. Explicitly, the four distinct types of such linear maps are
\begin{linenomath}
\begin{subequations}
\label{eq:linear_map_correspondence_rewrite}
\begin{alignat}{9}
&\widetilde{\bs{\ta}}: \mathcal{V}       && \to \mathcal{V},
&& \qquad \langle \bs{\pi} \,|\, \widetilde{\bs{\ta}} \, \bs{v} \rangle       && = \bs{\ta}(\bs{\pi}, \bs{v}),
&& \qquad \widetilde{\bs{\ta}} \in \mathrm{Hom}(\mathcal{V},\mathcal{V})             && \equiv \mathrm{End}(\mathcal{V}),\\
& \widetilde{\bs{\ta}}: \mathcal{V}^\star && \to \mathcal{V}^\star,
&& \qquad \langle \bs{v} \,|\, \widetilde{\bs{\ta}} \, \bs{\pi} \rangle       && = \bs{\ta}(\bs{v}, \bs{\pi}), 
&& \qquad \widetilde{\bs{\ta}} \in \mathrm{Hom}(\mathcal{V}^\star,\mathcal{V}^\star) && \equiv \mathrm{End}(\mathcal{V}^\star),\\
& \widetilde{\bs{\ta}}: \mathcal{V}^\star && \to \mathcal{V},
&& \qquad \langle \bs{\pi} \,|\, \widetilde{\bs{\ta}} \, \bs{\lambda} \rangle && = \bs{\ta}(\bs{\pi}, \bs{\lambda}),
&& \qquad \widetilde{\bs{\ta}} \in \mathrm{Hom}(\mathcal{V}^\star,\mathcal{V}),\\
& \widetilde{\bs{\ta}}: \mathcal{V}       && \to \mathcal{V}^\star,
&& \qquad \langle \bs{u} \,|\, \widetilde{\bs{\ta}} \, \bs{v} \rangle         && = \bs{\ta}(\bs{u}, \bs{v})
&& \qquad \widetilde{\bs{\ta}} \in \mathrm{Hom}(\mathcal{V},\mathcal{V}^\star).
\end{alignat}
\end{subequations}
\end{linenomath}
Here, $\bs{u}, \bs{v} \in \mathcal{V}$ and $\bs{\pi}, \bs{\lambda} \in \mathcal{V}^\star$ are arbitrary vectors and covectors, and we emphasised that the first two of~\eqref{eq:linear_map_correspondence_rewrite} are \emph{endomophisms}, i.e., linear maps of a vector space into itself. Therefore, the distinction between a second-order tensor and its associated linear map is typically not operationally relevant, and we shall drop the ``tilde'' for the case of the associated linear map, and just use the kernel symbol $\bs{\ta}$.

\subsection{Dual maps and the algebraic transpose}
\label{sec:algebraic_transpose}

Without introducing any metric structure, every linear map possesses a naturally associated action on the dual space. Let $\bs{\ta}:\mathcal{V} \to \mathcal{V}$ be a linear map of the vector space $\mathcal{V}$ into itself, i.e., an \emph{endomorphism}. The \emph{algebraic transpose} or \emph{dual} of $\bs{\ta}$ is the endomorphism $\bs{\ta}^{T}  :\mathcal{V}^{\star} \to \mathcal{V}^{\star}$ of $\mathcal{V}^\star$ defined by
\begin{linenomath}
\begin{align}
\label{eq:def_algebraic_transpose}
\langle \bs{v} \,|\, \bs{\ta}^{T} \bs{\pi} \rangle
=
\langle \bs{\pi} \,|\, \bs{\ta} \, \bs{v} \rangle,
\qquad
\forall \, \bs{v} \in \mathcal{V},
\quad
\forall \, \bs{\pi} \in \mathcal{V}^\star.
\end{align}
\end{linenomath}
Note that the algebraic transpose is denoted by a superscript uppercase $T$. In components~\eqref{eq:def_algebraic_transpose} reads
\begin{linenomath}
\begin{align}
v^j \, (\bs{\ta}^T)_j{}^i \, \pi_i = \pi_i \, \ta^i{}_j \, v^j,
\end{align}
\end{linenomath}
and, therefore
\begin{linenomath}
\begin{align}
\label{eq:AT_components}
(\bs{\ta}^T)_j{}^i = \ta^i{}_j.
\end{align}
\end{linenomath}
The familiar interchange of indices therefore reflects the action of the transpose on the dual space. Importantly, $\bs{\ta}$ and $\bs{\ta}^T$ belong to different tensor spaces, i.e.,
\begin{linenomath}
\begin{align}
\bs{\ta}\in\mathcal{V}^1{}_1,
\qquad
\bs{\ta}^T\in\mathcal{V}_1{}^1,
\end{align}
\end{linenomath}
hence, algebraic transposition should not be interpreted as an operation internal to the space of mixed tensors. Rather, it is a duality-induced correspondence between maps acting on vectors and maps acting on covectors. Therefore, the algebraic transposes of the four possible types of second-order tensor are
\begin{linenomath}
\begin{subequations}
\label{eq:algebraic_transpose_types}
\begin{alignat}{8}
\bs{\ta} & : \mathcal{V} && \to \mathcal{V},
&& \quad
\bs{\ta}   = \ta^i{}_j & \, \bs{e}_i \otimes \bs{e}^j
&  \qquad\Rightarrow\qquad
&  \bs{\ta}^T & : \mathcal{V}^\star && \to \mathcal{V}^\star,
\quad
&& \bs{\ta}^T = \ta^i{}_j & \, \bs{e}^j \otimes \bs{e}_i,
\\
\bs{\ta} & : \mathcal{V}^\star && \to \mathcal{V}^\star,
&& \quad
\bs{\ta}   = \ta_i{}^j & \, \bs{e}^i \otimes \bs{e}_j
&  \qquad\Rightarrow\qquad
&  \bs{\ta}^T & : \mathcal{V} && \to \mathcal{V},
\quad
&& \bs{\ta}^T = \ta_i{}^j & \, \bs{e}_j \otimes \bs{e}^i,
\\
\bs{\ta} & : \mathcal{V}^\star && \to \mathcal{V},
&& \quad
\bs{\ta}   = \ta^{ij} & \, \bs{e}_i \otimes \bs{e}_j
&  \qquad\Rightarrow\qquad
&  \bs{\ta}^T & : \mathcal{V}^\star && \to \mathcal{V},
\quad
&& \bs{\ta}^T = \ta^{ij} & \, \bs{e}_j \otimes \bs{e}_i,
\\
\bs{\ta} & : \mathcal{V} && \to \mathcal{V}^\star,
&& \quad
\bs{\ta}   = \ta_{ij} & \, \bs{e}^i \otimes \bs{e}^j
&  \qquad\Rightarrow\qquad
&  \bs{\ta}^T & : \mathcal{V} && \to \mathcal{V}^\star,
\quad
&& \bs{\ta}^T = \ta_{ij} & \, \bs{e}^j \otimes \bs{e}^i.
\end{alignat}
\end{subequations}
\end{linenomath}
It follows that the algebraic transpose preserves the tensor type of purely covariant and purely contravariant tensors, while it exchanges the two possible types of mixed tensors. This distinction is a direct consequence of the fact that transposition is defined through duality rather than through a metric structure.

This observation immediately explains why symmetry can be defined intrinsically for purely covariant or contravariant tensors but not for mixed tensors. For example, a covariant tensor $\bs{\ta}\in\mathcal{V}{}^2_0$ defines the bilinear form
\begin{linenomath}
\begin{align}
\bs{\ta} : \mathcal{V} \times \mathcal{V} \to \mathbb{R}
    :\quad (\bs{u},\bs{v}) \mapsto \bs{\ta}(\bs{u},\bs{v}) \equiv \langle \bs{u},\bs{\ta} \, \bs{v}\rangle ,
\end{align}
\end{linenomath}
and symmetry corresponds to invariance under interchange of the two vector arguments
\begin{linenomath}
\begin{align}
\langle \bs{u} \,|\, \bs{\ta}\bs{v}\rangle
=
\langle \bs{v} \,|\, \bs{\ta}\bs{u}\rangle
\qquad
\forall\,\bs{u},\bs{v}\in\mathcal{V}
\qquad
\Longleftrightarrow
\qquad
\bs{\ta}=\bs{\ta}^T, \quad \ta^{ij}=\ta^{ji}.
\end{align}
\end{linenomath}
The subspaces of all symmetric tensors in $\mathcal{V}{}^2_0$ and $\mathcal{V}{}^0_2$ are denoted $\mathrm{Sym}(\mathcal{V}{}^2_0)$ and $\mathrm{Sym}(\mathcal{V}{}^0_2)$, respectively.

Note that an analogous definition of symmetry, in terms of the algebraic transpose, does not hold for a mixed tensor. Since vectors and covectors are distinct geometric objects, the arguments of a mixed tensor cannot be interchanged, and the condition $\bs{\ta}=\bs{\ta}^T$ is meaningless for a mixed tensor.

\subsection{Metric tensor and the musical isomorphisms}
\label{sec:metric_tensor}
Let us denote by $\mathrm{Sym}^+(\mathcal{V}{}^0_2)$ the subspace of all symmetric and positive-definite covariant second-order tensors in $\mathcal{V}{}^0_2$. A tensor $\bs{g} \in \mathrm{Sym}^+(\mathcal{V}{}^0_2)$ is called a \emph{metric tensor}. The metric tensor $\bs{g}$ induces the scalar (or inner, or dot) product in the vector space $\mathcal{V}$:%\footnote{\color{purple}Comment for PN: Here, we followed your suggestion to remove the ``low dot'' notation for the scalar product, and just use $\langle \no , \no \rangle_{\bs{g}}$, which clearly indicates \emph{which} metric is being used. We reflected this change everywhere in the manuscript, as per your suggestion.}
\begin{linenomath}
\begin{align}
\label{eq:metric_inner_product_new}
\langle \bs{u},\bs{v}\rangle_{\bs{g}} \equiv \bs{g}(\bs{u},\bs{v}) = u^i \, g_{ij} \, v^j,
\qquad \forall \bs{u}, \bs{v} \in \mathcal{V}.
\end{align}
\end{linenomath}
Note the use of the bracket $\langle \no,\no \rangle_{\bs{g}}$, which clearly indicates \emph{which} metric is being used in the scalar product; this should not be confused with the Dirac bracket $\langle \no|\no \rangle$. of the vector-covector contraction~\eqref{eq:duality_pairing}. The pair $(\mathcal{V},\bs{g})$ is called a \emph{Euclidean vector space}, because the metric also induces the \emph{Euclidean norm}
\begin{linenomath}
\begin{align}
\label{eq:Euclidean_norm}
\| \bs{u} \| = \sqrt{ \langle \bs{u},\bs{u}\rangle_{\bs{g}}}
             = \sqrt{ u^i \, g_{ij} \, u^j },
\qquad \forall \bs{u} \in \mathcal{V}.
\end{align}
\end{linenomath}

Since the metric $\bs{g}$ is positive-definite, it is also invertible as a linear map, and its inverse $\bs{g}^{-1}$ is such that
\begin{linenomath}
\begin{align}
\label{eq:inverse_metric}
\bs{g}^{-1} \bs{g} = \bs{i},
\qquad
(\bs{g}^{-1})^{ij} \, g_{jk} = \delta^i{}_k,
\end{align}
\end{linenomath}
where $\bs{i} \in \mathcal{V}^1{}_1$ is the identity tensor of $\mathcal{V}$. The metric $\bs{g}$ and the inverse metric $\bs{g}^{-1}$ induce the \emph{musical isomorphisms}
\begin{linenomath}
\begin{subequations}
\begin{alignat}{9}
\flat  & : \mathcal{V}        && \to \mathcal{V}^\star 
      && : \bs{v}             && \mapsto \bs{v}^\flat, 
       & \qquad v_i   & = g_{ij} \, v^j,
\\
\sharp & : \mathcal{V}^\star  && \to \mathcal{V}
      && : \bs{\pi}           && \mapsto \bs\pi^\sharp,
       & \qquad \pi^i & = (\bs{g}^{-1})^{ij} \, \pi_j.
\end{alignat}
\end{subequations}
\end{linenomath}
Like the musical flat and sharp lower and raise a note by a semitone, respectively, the musical isomorphisms $\flat$ and $\sharp$ lower and raise indices. Once their action on vectors and covectors is established, they can also be used to lower and raise the indices of tensors of any order. For instance, the inverse metric $\bs{g}^{-1}$ can be obtained by raising the indices of the metric $\bs{g}$, i.e., using~\eqref{eq:inverse_metric}, we have
\begin{linenomath}
\begin{align}
\bs{g}^\sharp = \bs{g}^{-1} \bs{g} \, \bs{g}^{-1} = \bs{i} \, \bs{g}^{-1} = \bs{g}^{-1}
\quad \Rightarrow \quad
\bs{g}^\sharp \equiv \bs{g}^{-1},
\quad
g^{ij} \equiv (\bs{g}^{-1})^{ij}.
\end{align}
\end{linenomath}

\subsection{Metric transpose or adjoint}
\label{sec:metric_transpose}
When a metric is available, it is possible to introduce the concept of \emph{metric transpose} or \emph{adjoint} of a mixed tensor in $\mathcal{V}^1{}_1$ or $\mathcal{V}_1{}^1$. As we shall see, this is the algebraic transpose transformed by means of the musical isomorphisms. 

For an endomorphism $\bs{\ta}:\mathcal{V} \to \mathcal{V}$, which is equivalent to a tensor in $\mathcal{V}^1{}_1$, the metric transpose is the endomorphism $\bs{\ta}^t : \mathcal{V} \to \mathcal{V}$, again a tensor in $\mathcal{V}^1{}_1$, defined by
\begin{linenomath}
\begin{align}
\label{eq:adjoint_definition}
\langle \bs{u} , \bs{\ta} \, \bs{v} \rangle_{\bs{g}}
=
\langle \bs{\ta}^t \bs{u} , \bs{v} \rangle_{\bs{g}},
\qquad
u^i \, g_{ij} \, \ta^j{}_k \, v^k
=
(\bs{\ta}^t)^j{}_i \, u^i \, g_{jk} \, v^k,
\qquad
\forall\,\bs{u},\bs{v}\in\mathcal{V}.
\end{align}
\end{linenomath}
Note that the metric transpose is denoted by a superscript lowercase $t$, as opposed to the uppercase $T$ of the algebraic transpose.
Since $\bs{u}$ and $\bs{v}$ are arbitrary, we have
\begin{linenomath}
\begin{align}
g_{ij} \, \ta^j{}_k = (\bs{\ta}^t)^j{}_i \, g_{jk},
\end{align}
\end{linenomath}
and, since the metric tensor $\bs{g}$ is symmetric (i.e., $g_{ab} = g_{ba}$ and $g_{bc} = g_{cb}$), and considering the definition~\eqref{eq:AT_components} of the components of the algebraic transpose, we can write
\begin{linenomath}
\begin{align}
(\bs{\ta}^T)_k{}^j \, g_{ji} = g_{kj} \, (\bs{\ta}^t)^j{}_i
\quad \Rightarrow \quad
\bs{\ta}^T \bs{g} = \bs{g} \bs{\ta}^t.
\end{align}
\end{linenomath}
Finally, solving for $\bs{\ta}^t$, we obtain the expression of the metric transpose as
\begin{linenomath}
\begin{align}
\label{eq:adjoint_and_transpose}
\bs{\ta}^t = \bs{g}^{-1} \bs{\ta}^T \bs{g},
\qquad
(\bs{\ta}^t)^l{}_i = g^{lk} \, (\bs{\ta}^T)_k{}^j \, g_{ji},
\end{align}
\end{linenomath}
i.e., it is the algebraic transpose $\bs{\ta}^T$ with the first index raised and the second lowered. From the relation~\eqref{eq:adjoint_and_transpose}, we see the importance of distinguishing the algebraic transpose $\bs{\ta}^T$ from the metric transpose $\bs{\ta}^t$.

Unlike the algebraic transpose $\bs{\ta}^T$, the metric transpose $\bs{\ta}^t$ maps mixed tensors into mixed tensors of the same type. Consequently, notions such as symmetry and skew-symmetry become meaningful for endomorphisms only after a metric has been introduced. A mixed tensor $\bs{\ta}\in\mathcal{V}^1{}_1$ is said to be \emph{self-adjoint} or \emph{symmetric} with respect to the metric tensor $\bs{g}$, if it coincides with its metric transpose, i.e.,
\begin{linenomath}
\begin{align}
\label{eq:symmetric_mixed_tensor}
\langle \bs{u},\bs{\ta}\bs{v}\rangle_{\bs{g}}
=
\langle \bs{v},\bs{\ta}\bs{u}\rangle_{\bs{g}}
\qquad
\forall\,\bs{u},\bs{v}\in\mathcal{V}
\qquad
\Longleftrightarrow
\qquad
\bs{\ta} = \bs{\ta}^t = \bs{g}^{-1} \bs{\ta}^T \bs{g},
\qquad
\ta^i{}_l = g^{ij} \, (\bs{\ta}^t)_j{}^k \, g_{kl}.
\end{align}
\end{linenomath}
The space of all symmetric mixed tensors in $\mathcal{V}^1{}_1$ is denoted $\mathrm{Sym}(\mathcal{V}^1{}_1)$.

Note that it is in the sense of the metric-dependent definition~\eqref{eq:symmetric_mixed_tensor} that we can say that the identity tensor is symmetric: $\bs i^t=\bs i$.

Note also that symmetry of covariant or contravariant tensors (i.e., bilinear forms) is an intrinsic algebraic concept, whereas symmetry of mixed tensors is fundamentally related to the metric structure.

\subsection{Orthogonal tensors}
Let $\mathcal{U}$ and $\mathcal{V}$ be $n$-dimensional vector spaces spaces with metric tensors $\bs{G}$ and $\bs{g}$ and identity tensors $\bs{I}$ and $\bs{i}$, respectively. A two-point tensor $\bs{R}\in\mathrm{Hom}(\mathcal{U},\mathcal{V})$ (a homomorphism between two different vector spaces) is \emph{orthogonal} if it preserves the inner product, i.e., we have
\begin{linenomath}
\begin{equation}
\label{eq:orthogonal_def_two-point}
\langle \bs{W} , \bs{Z} \rangle_{\bs{G}} = \langle \bs{R} \, \bs{W} , \bs{R} \, \bs{Z} \rangle_{\bs{g}}
,
\qquad
\forall\,\bs{W},\bs{Z} \in \mathcal{U}.
\end{equation}
\end{linenomath}
Using the definition~\eqref{eq:adjoint_definition} of metric transpose,
\begin{linenomath}
\begin{align}
\langle \bs{R} \, \bs{W} , \bs{R} \, \bs{Z} \rangle_{\bs{g}} =
\langle \bs{R}^t \bs{R} \, \bs{W} , \bs{Z} \rangle_{\bs{G}},
\end{align}
\end{linenomath}
and, comparing with \eqref{eq:orthogonal_def_two-point}, we obtain the fundamental property of orthogonal tensors as
\begin{linenomath}
\begin{align}
\bs{R}^t\bs{R} = \bs{I} \quad \text{and} \quad  \bs{R}\bs{R}^t = \bs{i},
\quad \Rightarrow \quad
\bs{R}^t = \bs{G}^{-1} \, \bs{R}^T \bs{g} \equiv \bs{R}^{-1},
\end{align}
\end{linenomath}
i.e., the \emph{metric} transpose $\bs{R}^t$ of an orthogonal tensor $\bs{R}$ coincides with its inverse $\bs{R}^{-1}$.
%\footnote{\color{purple}Comment for PN: In this case, we \emph{do} need the metric transpose, which we denote with the lowercase $t$ superscript.} 
Furthermore, by Binet's theorem, we have
\begin{linenomath}
\begin{align}
\det(\bs{R}^t\bs{R})=\det(\bs{R}^t)\det(\bs{R})=[\det(\bs{R})]^{2}=1,
\end{align}
\end{linenomath}
which implies
\begin{linenomath}
\begin{align}
\det(\bs{R})=\pm1.
\end{align}
\end{linenomath}
where the positive sign corresponds to \emph{proper orthogonal tensors} (or proper rotations), whereas those with determinant $-1$ are improper rotations.

For a tensor $\bs{q}\in\mathrm{End}(\mathcal{V})$ (an endomorphism, i.e., a homomorphism of a space into itself), the orthogonality condition~\eqref{eq:orthogonal_def_two-point} reads
\begin{linenomath}
\begin{align}
\label{eq:orthogonal_def_endomorphism}
\langle \bs{q} \, \bs{w} , \bs{q} \, \bs{z} \rangle_{\bs{g}} =
\langle \bs{w} , \bs{z} \rangle_{\bs{g}}
,
\end{align}
\end{linenomath}
where $\bs{g}$ is the metric in $\mathcal{V}$, which is equivalent to
%\footnote{\color{purple}Comment for PN: We always prefer to \emph{distinguish} the identity $\bs{i}$ in physical space (here, in the vector space $\mathcal{V}$) from the identity $\bs{I}$ in the material body (here, in the vector space $\mathcal{U}$. This notation is from the book by \citet{marsden1983mathematical}, which I love, as you know :o) \; Moreover, I normally use $\bs{1}$, which is the equivalent of your $\mathds{1}$, for the \emph{shifter}, i.e., the \emph{two-point identity}.}
%
\begin{linenomath}
\begin{align}
\bs{q}^t \bs{q} = \bs{q} \, \bs{q}^t = \bs{i}
\quad \Rightarrow \quad
\bs{q}^t = \bs{g}^{-1} \bs{q}^T \bs{g} \equiv \bs{q}^{-1}.
\end{align}
\end{linenomath}
Orthogonal tensors $\bs{q}\in\mathrm{End}(\mathcal{V})$ constitute the \emph{orthogonal group} $\mathrm{SO}(\mathcal{V})$.

\subsection{Some basic definitions in continuum kinematics}
\label{sec:continuum_kinematics}
In this work, as customarily done in the literature \citep[e.g.,][]{marsden1983mathematical}, we assume that the physical space $\mathscr{S}$ is equipped with a metric tensor, i.e., a covariant, symmetric and positive definite tensor field
\begin{linenomath}
\begin{align}
\bs{g} : \mathscr{S} \to \mathrm{Sym}^+([T\mathscr{S}]^0_2) : \quad x \mapsto \bs{g}(x) \in \mathrm{Sym}^+([T_x\mathscr{S}]^0_2)
\end{align}
\end{linenomath}
where $T\mathscr{S}$ is the tangent bundle of $\mathscr{S}$ and $T_x\mathscr{S}$ is the tangent space of $\mathscr{S}$ at point $x$. We assume to always calculate the covariant derivatives of tensor fields of any order with the $\bs{g}$-\emph{Levi-Civita connection} \citep{marsden1983mathematical,epstein2010geometrical}, which is compatible with the metric $\bs{g}$, i.e., is such that the gradient $\mathrm{grad}\,\bs{g}$, whose components are the covariant derivatives $g_{ij|k}$ of $\bs{g}$, vanishes identically, and is torsion-free, which implies that the Christoffel symbols $\gamma^i{}_{kj}$ are symmetric in their low indices, and related to the components of the metric tensor $\bs{g}$ via \citep[e.g.,][]{marsden1983mathematical}
\begin{linenomath}
\begin{align}
\gamma^i{}_{kj} = \tfrac{1}{2} \, g^{il} \, (g_{lk,j} + g_{lj,k} - g_{jk,l}).
\end{align}
\end{linenomath}
The covariant derivative of a vector field $\bs{u}$ is given by the gradient
\begin{linenomath}
\begin{align}
\label{eq:covariant_derivative}
\mathrm{grad}\,\bs{u} = \left[ u^i{}_{,j} + \gamma^i{}_{kj} \, u^k \right] \bs{e}_i \otimes \bs{e}^j
                      = u^i{}_{|j} \, \bs{e}_i \otimes \bs{e}^j,
\end{align}
\end{linenomath}
where the vertical bar in $u^i{}_{|j}$ denotes covariant differentiation.

The substantial derivative (material derivative) of a vector field $\bs{u}$ is given by 
\begin{linenomath}
\begin{align}
\label{eq:substantial_derivative_vector_field}
\dot{\bs{u}} \equiv \obj{}{\bs{u}} = [\mathrm{grad}\,\bs{u}] \, \bs{v} + \partial_t \bs{u}
                                        = [u^i{}_{|j} \, v^j + \partial_t u^i] \, \bs{e}_i,
\end{align}
\end{linenomath}
where $\bs{v}$ is the (Eulerian) velocity of the body. Since the metric tensor $\bs{g}$ is assumed to be time-independent, its substantial derivative (material derivative) vanishes identically:
\begin{linenomath}
\begin{align}
\label{eq:substantial_derivative_metric_tensor}
\dot{\bs{g}} \equiv \obj{}{\bs{g}} = [\mathrm{grad}\,\bs{g}] \, \bs{v} + \partial_t \bs{g} = \bs{0}.
\end{align}
\end{linenomath}

The velocity gradient is, unsurprisingly, the gradient of the Eulerian velocity field, i.e.,
\begin{linenomath}
\begin{align}
\label{eq:velocity_gradient}
\bs{l} = \mathrm{grad}\,\bs{v},
\qquad
l^i{}_j = v^i{}_{|j} = v^i{}_{,j} + \gamma^i{}_{kj} \, v^k
\end{align}
\end{linenomath}
The velocity gradient is an ``up-down'' \emph{mixed} tensor and can be decomposed into symmetric and skew symmetric parts with respect to the \emph{metric transpose} induced by $\bs{g}$, as
\begin{linenomath}
\begin{subequations}
\begin{alignat}{5}
\label{eq:velocity_gradient_decomposition}
\bs{l}            & = \bs{\mathfrak{d}} + \bs{\mathfrak{w}} && = \mathrm{sym}(\bs{l}) + \mathrm{skew}(\bs{l}), \\
\label{eq:deformation_rate}
\bs{\mathfrak{d}} & = \mathrm{sym}(\bs{l})  && = \tfrac{1}{2} \, (\bs{l} + \bs{l}^t), \\
\label{eq:vorticity}
\bs{\mathfrak{w}} & = \mathrm{skew}(\bs{l}) && = \tfrac{1}{2} \, (\bs{l} - \bs{l}^t),
\end{alignat}
\end{subequations}
\end{linenomath}
where $\bs{\mathfrak{d}}$ is the \emph{mixed deformation rate} and $\bs{\mathfrak{w}}$ is the \emph{mixed vorticity} or \emph{mixed spin tensor}.

The \emph{covariant velocity gradient} is defined as
\begin{linenomath}
\begin{align}
\label{eq:covariant_velocity_gradient}
\bs{l}^\flat = \bs{g} \, \bs{l} = \bs{g} \, \mathrm{grad}\,\bs{v},
\qquad
l_{ij} = g_{ik} \, v^k{}_{|j} = v_{i|j},
\end{align}
\end{linenomath}
where we exploited the fact that $\mathrm{grad}\,\bs{g}$, with components $g_{ip|j}$, vanishes identically in the $\bs{g}$-Levi-Civita connection \citep{marsden1983mathematical,epstein2010geometrical}. The covariant velocity gradient can be decomposed into symmetric and skew-symmetric parts, using the \emph{algebraic transpose}, as
\begin{linenomath}
\begin{subequations}
\begin{alignat}{5}
\label{eq:covariant_velocity_gradient_decomposition}
\bs{l}^\flat   & = \bs{d} + \bs{w} && = \mathrm{sym}(\bs{l}^\flat) + \mathrm{skew}(\bs{l}^\flat), \\
\label{eq:covariant_deformation_rate}
\bs{d} & = \mathrm{sym}(\bs{l}^\flat)  && = \tfrac{1}{2} \, (\bs{g} \, \bs{l} + \bs{l}^T \bs{g})
                                       && = \bs{g} \, \bs{\mathfrak{d}} = \bs{\mathfrak{d}}^\flat, \\
\label{eq:covariant_vorticity}
\bs{w} & = \mathrm{skew}(\bs{l}^\flat) && = \tfrac{1}{2} \, (\bs{g} \, \bs{l} - \bs{l}^T \bs{g})
                                       && = \bs{g} \, \bs{\mathfrak{w}} = \bs{\mathfrak{w}}^\flat,
\end{alignat}
\end{subequations}
\end{linenomath}
where $\bs{d}$ is the \emph{covariant deformation rate} and $\bs{w}$ is the \emph{covariant vorticity} or \emph{covariant spin tensor}, and they are clearly related to their mixed counterparts $\bs{\mathfrak{d}}$ and $\bs{\mathfrak{w}}$ by means of an index lowering operation

\section{Corotational objective rates}
\label{sec:corotational_objective_rates}
In Continuum Mechanics, the terminology \emph{objective rate} of a tensor is usually associated with a rate that is invariant under superposed rigid motions. Following \citet{neff2025natural}, we denote arbitrary objective rates with $\obj{\#}{\no}$ and \emph{corotational} objective rates with $\obj{\circ}{\no}$. 

\citet{meyers2000some} noted that an arbitrary objective rate of a second-order tensor $\bs{\ta}$ is usually in the form
\begin{linenomath}
\begin{align}
\label{eq:arbitrary_objective_rate_Meyers}
\obj{\#}{\bs{\ta}} = \obj{}{\bs{\ta}} + \bs{\mathcal{L}} \, \bs{\ta} + \bs{\ta} \, \bs{\mathcal{R}},
\end{align}
\end{linenomath}
where the \emph{characterising tensors} $\bs{\mathcal{L}}$ and $\bs{\mathcal{R}}$ depend on the specific rate at hand and
\begin{linenomath}
\begin{align}
\label{eq:substantial_derivative_tensor_A}
\dot{\bs{\ta}} \equiv \obj{}{\bs{\ta}} = [\mathrm{grad}\,\bs{\ta}] \, \bs{v} + \partial_t \bs{\ta}
\end{align}
\end{linenomath}
is the substantial derivative (or material derivative) of $\bs{\ta}$, in which the form of the covariant derivative involved in $\mathrm{grad}\,\bs{\ta}$ depends on the form of the tensor $\bs{\ta}$, and $\bs{v}$ is the velocity field. Following the works of \citet{prager1961elementary} and \citet{guo1963time}, \citet{meyers2000some} stated that an objective rate $\obj{\#}{\no}$ must satisfy four natural physical requirements, for any isotropic scalar-valued function
\begin{linenomath}
\begin{align}
\label{eq:function_f}
\widehat{f} : \mathrm{Sym}([T\mathscr{S}]^1{}_1) \to \mathbb{R} : \quad \bs{\ta} \mapsto f = \widehat{f}(\bs{\ta})
\end{align}
\end{linenomath}
of a symmetric second-order tensor $\bs{\ta}$. Denoting by $\bs{i}$ the spatial identity tensor \citep{marsden1983mathematical} and using the notation of \citet{neff2024truesdell}, these requirements read
\begin{itemize}
\item the rate must satisfy the partial chain rule%\footnote{\color{green}PN's comment: Use $\widehat{f}(\bs{\ta})$ {\color{purple} [Comment for PN: Now we use \emph{both} $f$ and $\widehat{f}(\bs{\ta})$]}} %\footnote{\label{foot:Lie}\color{green}PN's comment: But is this not true for a Lie derivative? {\color{purple} [Comment for PN: I confirm that this is \emph{not} true for a Lie derivative. It is $f = \widehat{f}(\bs{a})$ that makes it fail for a Lie derivative. For a generic scalar field $f$, it does work. This is what I am trying to say in Remark~\ref{remark:Lie_derivative_mixed_up-down}, which I have now modified]}}
\begin{linenomath}
\begin{align}
\label{eq:partial_chain_rule_Neff}
\obj{\#}{f \, \bs{i}} =
\obj{\#}{\widehat{f}(\bs{\ta}) \, \bs{i}}
& = \left[ \frac{\partial \widehat{f}}{\partial \bs{\ta}}(\bs{\ta}) : \obj{\#}{\bs{\ta}} \right] \bs{i},
\end{align}
\end{linenomath}
\item the rate must satisfy a partial product rule, implying that it vanishes for the identity tensor $\bs{i}$, i.e.,
\begin{linenomath}
\begin{align}
\obj{\#}{\,\bs{i}\,} = \obj{\#}{\bs{i}^2} = \obj{\#}{\,\bs{i}\,} \, \bs{i} + \bs{i} \, \obj{\#}{\,\bs{i}\,} = 2 \, \obj{\#}{\,\bs{i}\,}
\quad
\Rightarrow
\quad
\obj{\#}{\,\bs{i}\,} = \bs{0},
\end{align}
\end{linenomath}
\item the rate of a symmetric tensor $\bs{\ta}$ must remain symmetric,
\begin{linenomath}
\begin{align}
\obj{\#}{\no} : \mathrm{Sym}([T\mathscr{S}]^1{}_1) \to \mathrm{Sym}([T\mathscr{S}]^1{}_1),
\end{align}
\end{linenomath}
\item the partial chain rule~\eqref{eq:partial_chain_rule_Neff} must reduce to%\footnote{\color{green}PN's comment: So is this true for a Lie derivative? {\color{purple} [Comment for PN: Not when $f = \widehat{f}(\bs{a})$: see Footnote~\ref{foot:Lie}.}}
\begin{linenomath}
\begin{align}
\label{eq:objective_rate_condition}
\obj{\#}{f \, \bs{i}} =
\obj{\#}{\widehat{f}(\bs{\ta}) \, \bs{i}} =
\obj{}{f \, \bs{i}} =
\obj{}{f} \; \bs{i},
\end{align}
\end{linenomath}
where
\begin{linenomath}
\begin{align}
\label{eq:substantial_derivative_f}
\dot{f} \equiv \obj{}{f} =
\langle \mathrm{grad}\,f \,|\, \bs{v} \rangle + \partial_t f = f_{,i} \, v^i + \partial_t f =
\frac{\partial \widehat{f}}{\partial \bs{\ta}}(\bs{\ta}) : \obj{}{\bs{\ta}}
\end{align}
\end{linenomath}
is the substantial derivative (or material derivative) of $f$, expressed in terms of the derivatives of $\widehat{f}$ and the substantial derivative~\eqref{eq:substantial_derivative_tensor_A} of $\bs{\ta}$.
\end{itemize}
What \citet{meyers2000some} intended with ``objective'' is an objective rate such that the condition~\eqref{eq:objective_rate_condition} is satisfied, and showed that all such objective rates are also \emph{corotational}, which, in turn, implies that the tensors $\bs{\mathcal{L}}$ and $\bs{\mathcal{R}}$ are skew-symmetric.

\begin{remark}
The requirement~\eqref{eq:objective_rate_condition} is natural because it reflects the fact that isotropic scalar-valued functions $f = \widehat{f}(\bs{\ta})$ of a symmetric tensor $\bs{\ta}$, which are important in isotropic elasticity, are \emph{already objective}, and therefore should reduce to the simple substantial derivative (material derivative). In elasticity, usually the argument of these isotropic scalar-valued functions is the left Cauchy--Green deformation tensor $\bs{b} = \bs{F} \, \bs{F}^t = \bs{F} \, \bs{G}^{-1} \bs{F}^T \bs{g}$, which is valued in $\mathrm{Sym}([T\mathscr{S}]^1{}_1)$, i.e., $f : \bs{b} \mapsto f = \widehat{f}(\bs{b})$. Under a superimposed rigid body motion in which the rotation is described by the orthogonal tensor $\bs{q}$, valued in $\mathrm{SO}(T\mathscr{S})$, we have
\begin{linenomath}
\begin{align}
\bs{F} \mapsto \bs{q} \, \bs{F},
\qquad
\bs{b} =\bs{F} \, \bs{F}^t \mapsto \bs{q} \, \bs{F} \, \bs{F}^t \bs{q}^t = \bs{q} \, \bs{b} \, \bs{q}^t.
\end{align}
\end{linenomath}
Since $f = \widehat{f}(\bs{b})$ is isotropic, by definition, we have that, for all $\bs{q}$ valued in $\mathrm{SO}(T\mathscr{S})$,
\begin{linenomath}
\begin{align}
f = \widehat{f}(\bs{b}) = \widehat{f}(\bs{q} \, \bs{b} \, \bs{q}^t).
\end{align}
\end{linenomath}
Therefore, under the same rigid motion whose rotation is described by $\bs{q}$, the tensor function
\begin{linenomath}
\begin{align}
\widehat{\bs{s}} : \mathrm{Sym}([T\mathscr{S}]^1{}_1) \to \mathrm{Sym}([T\mathscr{S}]^1{}_1) : \quad
\bs{b} \mapsto \widehat{\bs{s}}(\bs{b}) = \widehat{f}(\bs{b}) \, \bs{i}
\end{align}
\end{linenomath}
transforms as
\begin{linenomath}
\begin{align}
\widehat{\bs{s}}(\bs{q} \, \bs{b} \, \bs{q}^t) =
\widehat{f}(\bs{q} \, \bs{b} \, \bs{q}^t) \, \bs{i} =
\widehat{f}(\bs{b}) \, \bs{q} \, \bs{i} \, \bs{q}^t =
\bs{q} \, \big[ \widehat{f}(\bs{b}) \, \bs{i} \big] \, \bs{q}^t =
\bs{q} \, \widehat{\bs{s}}(\bs{b}) \, \bs{q}^t,
\end{align}
\end{linenomath}
and is thus \emph{automatically} objective. The very purpose of an objective rate $\obj{\#}{\no}$ is to ``correct'' the substantial derivative (material derivative) $\obj{}{\no}$ so to restore objectivity. Since $\widehat{\bs{s}}(\bs{b}) = \widehat{f}(\bs{b}) \, \bs{i}$ is already objective, no correction is needed, and thus~\eqref{eq:objective_rate_condition} should hold.
\end{remark}

The results of \citet{meyers2000some} were implicitly obtained for mixed ``up-down'' symmetric tensor fields $\bs{\ta}$ valued in $\mathrm{Sym}([T\mathscr{S}]^1{}_1)$. The goal of this work is to carefully show that objective rates that satisfy~\eqref{eq:objective_rate_condition} are corotational, for \emph{all four} possible types of symmetric second-order tensor fields.

In our analysis, we prefer to rewrite the expression~\eqref{eq:arbitrary_objective_rate_Meyers} with $-\bs{\mathcal{L}}$ in place of $\bs{\mathcal{L}}$ and $-\bs{\mathcal{R}}$ in place of $\bs{\mathcal{R}}$, for reasons that will be explained later in Remark~\ref{remark:change_of_sign}, i.e.,
\begin{linenomath}
\begin{align}
\label{eq:arbitrary_objective_rate}
\obj{\#}{\bs{\ta}} = \obj{}{\bs{\ta}} - \bs{\mathcal{L}} \, \bs{\ta} - \bs{\ta} \, \bs{\mathcal{R}}.
\end{align}
\end{linenomath}
Substituting~\eqref{eq:arbitrary_objective_rate}, \eqref{eq:substantial_derivative_f} and~\eqref{eq:partial_chain_rule_Neff} into the requirement~\eqref{eq:objective_rate_condition}, we obtain
%\footnote{\color{green} PN's comment: Why is this clear? Also, put the argument at the ``numerator'' {\color{purple}[Comment for PN: we are using the rule of derivation of composed functions. Technically, we should write $f = \widehat{f} \circ \bs{\ta}$ and in fact we treat it as a composed function. Also, please note that SF is very religious about putting the argument \emph{after} the derivative, and not inside: the rationale is that one first derives and \emph{then} evaluates at a specific value of the argument]} {\color{green} PN's comment: I am the mathematician, no?} {\color{purple} [Comment for PN: But one would never write $[\mathfrak{f}(x)]'$ (first evaluate and then derive) in place of $\mathfrak{f}'(x)$ (first derive, then evaluate)...]}} %{\color{red}[SF \& MA: Decide what to do with double contractions... perhaps we should go with $\langle \no|\no \rangle$ everywhere...]}
%
\begin{linenomath}
\begin{align}
\frac{\partial \widehat{f}}{\partial \bs{\ta}}(\bs{\ta}) : \left(\obj{}{\bs{\ta}} - \bs{\mathcal{L}} \, \bs{\ta} - \bs{\ta} \, \bs{\mathcal{R}} \right) =
\frac{\partial \widehat{f}}{\partial \bs{\ta}}(\bs{\ta}) : \obj{}{\bs{\ta}}
\end{align}
\end{linenomath}
%
%%
%\begin{linenomath}
%\begin{subequations}
%\label{eq:objective_function_derivatives}
%\begin{alignat}{3}
%\dot{f}
%& = \frac{\partial \widehat{f}}{\partial \bs{\ta}}(\bs{\ta}) : \dot{\bs{\ta}},
%\\  
%\obj{\#}{f}
%& = \frac{\partial \widehat{f}}{\partial \bs{\ta}}(\bs{\ta}) : \obj{\#}{\bs{\ta}}
%&& = \frac{\partial \widehat{f}}{\partial \bs{\ta}}(\bs{\ta}) : \left(\dot{\bs{\ta}} - \bs{\mathcal{L}} \, \bs{\ta} - \bs{\ta} \, \bs{\mathcal{R}} \right) \nonumber\\
%&
%&& = \frac{\partial \widehat{f}}{\partial \bs{\ta}}(\bs{\ta}) : \dot{\bs{\ta}}
%  - \frac{\partial \widehat{f}}{\partial \bs{\ta}}(\bs{\ta}) : \left( \bs{\mathcal{L}} \, \bs{\ta} + \bs{\ta} \, \bs{\mathcal{R}} \right).
%\end{alignat}
%\end{subequations}
%\end{linenomath}
%%
from which
\begin{linenomath}
\begin{equation}
\label{eq:obj_tensor_condition_pre}
\frac{\partial \widehat{f}}{\partial \bs{\ta}}(\bs{\ta}) : \left( \bs{\mathcal{L}} \, \bs{\ta} + \bs{\ta} \, \bs{\mathcal{R}} \right)=0.
\end{equation}
\end{linenomath}
By setting
\begin{linenomath}
\begin{equation}
\label{eq:derivative_of_f_hat}
\bs{\ty} = \frac{\partial \widehat{f}}{\partial \bs{\ta}}(\bs{\ta}),
\end{equation}
\end{linenomath}
we can write~\eqref{eq:obj_tensor_condition_pre} in a more compact notation as
\begin{linenomath}
\begin{equation}
\label{eq:obj_tensor_condition}
\bs{\ty} : \left( \bs{\mathcal{L}} \, \bs{\ta} + \bs{\ta} \, \bs{\mathcal{R}} \right) = 0,
\end{equation}
\end{linenomath}
which coincides with Equation~(19) in the work by \citet{meyers2000some}. %{\color{red}[TOO QUICK!]} Therefore, an objective rate is \emph{corotational}, i.e., it satisfies condition~\eqref{eq:objective_rate_condition}, if, and only if, condition~\eqref{eq:obj_tensor_condition} is satisfied for any isotropic function $f$.

We consider tensors $\bs{\mathcal{L}}$ and $\bs{\mathcal{R}}$ in condition~\eqref{eq:obj_tensor_condition} and aim at finding what type of tensor they are and what relation there is between them, for all \emph{four} types of second-order tensors~\eqref{eq:four_types_second-order_vector_spaces}, which, as tensor fields defined in physical space, read
\begin{linenomath}
\begin{subequations}
\label{eq:four_types_second-order}
\begin{alignat}{7}
\label{eq:tensor_up-down}
& \text{mixed ``up-down''} \quad
&& \bs{\ta} = \ta^i{}_j \, \bs{e}_i \otimes \bs{e}^j,
&& \quad \text{ valued in } [T\mathcal{S}]^1{}_1,
\\
\label{eq:tensor_down-up}
& \text{mixed ``down-up''} \quad
&& \bs{\ta} = \ta_i{}^j \, \bs{e}^i \otimes \bs{e}_j, 
&& \quad \text{ valued in } [T\mathcal{S}]_1{}^1,
\\
\label{eq:tensor_contravariant}
& \text{contravariant} \quad
&& \bs{\ta} = \ta^{ij} \, \bs{e}_i \otimes \bs{e}_j,
&& \quad \text{ valued in } [T\mathcal{S}]^2_0,
\\
\label{eq:tensor_covariant}
& \text{covariant} \quad
&& \bs{\ta} = \ta_{ij} \, \bs{e}^i \otimes \bs{e}^j,
&& \quad \text{ valued in } [T\mathcal{S}]^0_2.
\end{alignat}
\end{subequations}
\end{linenomath}
It is important to notice that $\bs{\ta}$ and $\bs{\ty} = (\partial \widehat{f} / \partial \bs{\ta})(\bs{\ta})$ are \emph{never} tensors of the same type. Rather, they are \emph{dual} of each other, in the sense that they can \emph{always} double-contract. In practical terms, their indices are \emph{always} of the \emph{opposite} type, i.e.,
\begin{linenomath}
\begin{alignat}{3}
& \bs{\ta} = \ta^i{}_j \, \bs{e}_i \otimes \bs{e}^j
& \qquad \text{corresponds to} \qquad & \bs{\ty} = \ty_i{}^j \, \bs{e}^i \otimes \bs{e}_j
&& = \frac{\partial \widehat{f}}{\partial \ta^i{}_j}(\bs{\ta}) \, \bs{e}^i \otimes \bs{e}_j, \\
& \bs{\ta} = \ta_i{}^j \, \bs{e}^i \otimes \bs{e}_j
& \qquad \text{corresponds to} \qquad & \bs{\ty} = \ty^i{}_j \, \bs{e}_i \otimes \bs{e}^j
&& = \frac{\partial \widehat{f}}{\partial \ta_i{}^j}(\bs{\ta}) \, \bs{e}_i \otimes \bs{e}^j, \\
& \bs{\ta} = \ta^{ij} \, \bs{e}_i \otimes \bs{e}_j
& \qquad \text{corresponds to} \qquad & \bs{\ty} = \ty_{ij} \, \bs{e}^i \otimes \bs{e}^j
&& = \frac{\partial \widehat{f}}{\partial \ta^{ij}}(\bs{\ta}) \, \bs{e}^i \otimes \bs{e}^j,  \\
& \bs{\ta} = \ta_{ij} \, \bs{e}^i \otimes \bs{e}^j
& \qquad \text{corresponds to} \qquad & \bs{\ty} = \ty^{ij} \, \bs{e}_i \otimes \bs{e}_j
&& = \frac{\partial \widehat{f}}{\partial \ta_{ij}}(\bs{\ta}) \, \bs{e}_i \otimes \bs{e}_j.
\end{alignat}
\end{linenomath}
It is convenient to treat the case of mixed tensors, contravariant tensors and covariant tensors separately. We shall see that the two types of mixed tensors~\eqref{eq:tensor_up-down} and~\eqref{eq:tensor_down-up} have perfectly analogous behaviour. In contrast, for contravariant tensors~\eqref{eq:tensor_contravariant} and covariant tensors~\eqref{eq:tensor_covariant}, we shall reduce to the case of mixed ``up-down'' tensors, by post-multiplying by the metric tensor $\bs{g}$ or pre-multiplying by the inverse metric tensor $\bs{g}^{-1}$, respectively.

\subsection{Case of mixed ``up-down'' tensors}
\label{sec:mixed_up-down_tensors}
Since $f = \widehat{f}(\bs{\ta})$ is, by hypothesis, a scalar-valued \emph{isotropic} function of $\bs{\ta}$, it must be a function of the orthogonal invariants of $\bs{\ta}$. Therefore, by virtue of the Cayley--Hamilton Theorem, its derivative $\bs{\ty} = (\partial \widehat{f} / \partial \bs{\ta})(\bs{\ta})$
\begin{itemize}
\item must be expressible as a second-order polynomial in $\bs{\ta}^T$, whose coefficients are function of the orthogonal invariants of $\bs{\ta}$;
\item must commute with $\bs{\ta}^T$.
\end{itemize}
We emphasise that the Cayley--Hamilton Theorem is, strictly speaking, valid \emph{exclusively} for mixed ``up-down'' tensor fields~\eqref{eq:tensor_up-down} valued in $[T\mathcal{S}]^1{}_1$, which can also be seen as linear maps of $T\mathcal{S}$ into itself, or mixed ``down-up'' tensor fields~\eqref{eq:tensor_down-up} valued in $[T\mathcal{S}]_1{}^1$, which can also be seen as linear maps of $T^\star\mathcal{S}$ into itself. We also remark that the symmetry of $\bs{\ta}$ implies a condition on the \emph{metric} transpose $\bs{\ta}^t$, i.e., $\bs{\ta}^t = \bs{\ta}$, and \emph{not} on the algebraic transpose $\bs{\ta}^T$, and that we \emph{must} keep the distinction between $\bs{\ta}$ and $\bs{\ta}^T$.
%\footnote{\color{green}PN's comment: Difficult {\color{purple}[Comment for PN: Let us discuss how to make this simpler]}}

The characteristic polynomial of the mixed ``up-down'' tensor field $\bs{\ta}$ is
\begin{linenomath}
\begin{align}
\det(\bs{\ta} - \lambda \, \bs{i}) = 0,
\end{align}
\end{linenomath}
which gives
\begin{linenomath}
\begin{align}
\lambda^3 - I_1 \lambda^2 + I_2 \lambda - I_3 = 0,
\end{align}
\end{linenomath}
where
\begin{linenomath}
\begin{subequations}
\label{eq:orthogonal_invariants}
\begin{alignat}{3}
I_1(\bs{\ta}) & = \mathrm{tr}(\bs{\ta})
             && = \bs{i}^T : \bs{\ta},\\
I_2(\bs{\ta}) & = \tfrac12\big[ (\mathrm{tr} \, \bs{\ta})^2 - \mathrm{tr}(\bs{\ta}^2) \big]
             && = \tfrac12\big[ (\bs{i}^T : \bs{\ta})^2 - \bs{i}^T : (\bs{\ta} \bs{\ta}) \big],  \\
I_3(\bs{\ta}) & = \det(\bs{\ta}),
\end{alignat}
\end{subequations}
\end{linenomath}
are the orthogonal invariants of $\bs{\ta}$. The derivatives of the invariants are
\begin{linenomath}
\begin{subequations}
\label{eq:derivatives_of_orthogonal_invariants}
\begin{align}
\frac{\partial{I_1}}{\partial{\bs{\ta}}}(\bs{\ta})& = \bs{i}^T,\\
\frac{\partial{I_2}}{\partial{\bs{\ta}}}(\bs{\ta})& = I_1 \, \bs{i}^T - \bs{\ta}^T,\\
\frac{\partial{I_3}}{\partial{\bs{\ta}}}(\bs{\ta})& = I_3 \, \bs{\ta}^{-T}.
\end{align}
\end{subequations}
\end{linenomath}
Since $f = \widehat{f}(\bs{\ta})$ is a scalar-valued isotropic function of $\bs{\ta}$ by hypothesis, it must depend on $\bs{\ta}$ \emph{exclusively} through the orthogonal invariants~\eqref{eq:orthogonal_invariants} of $\bs{\ta}$. Therefore its derivative with respect to $\bs{\ta}$ must necessarily be a linear combination of the derivatives~\eqref{eq:derivatives_of_orthogonal_invariants} of the orthogonal invariants, i.e., it must be a linear combination of $\bs{i}^T$, $\bs{\ta}^T$ and $\bs{\ta}^{-T}$ \citep{richter1948isotrope, graban2019commented}.
%\footnote{\color{green}PN's comment: Cite Richter, Rivlin-Ericksen {\color{purple}[Comment for PN: We now cite \citet{richter1948isotrope} and your translation \citet{graban2019commented}]}}. 
This can be written as a second-order polynomial in $\bs{\ta}^T$. Indeed, applying the Cayley--Hamilton theorem to $\bs{\ta}$ reads
\begin{linenomath}
\begin{align}
\label{eq:Hamilton-Cayley}
\bs{\ta}^3 - I_1(\bs{\ta}) \, \bs{\ta}^2 + I_2(\bs{\ta}) \, \bs{\ta} - I_3(\bs{\ta}) \, \bs{i} = \bs{0},
\end{align}
\end{linenomath}
from which the inverse transpose is obtained by multiplying by $\bs{\ta}^{-1}$, solving for $\bs{\ta}^{-1}$ and then transposing, as
\begin{linenomath}
\begin{align}
\bs{\ta}^2 - I_1(\bs{\ta}) \, \bs{\ta} + I_2(\bs{\ta}) \, \bs{i} - I_3(\bs{\ta}) \, \bs{\ta}^{-1} = \bs{0}
\qquad \Rightarrow \qquad
\bs{\ta}^{-T} = \frac{1}{I_3}(\bs{\ta}) \left[ (\bs{\ta}^T)^2 - I_1(\bs{\ta}) \, \bs{\ta}^T + I_2(\bs{\ta}) \, \bs{i}^T \right].
\end{align}
\end{linenomath}
The derivative must have the form
\begin{linenomath}
\begin{equation}
\label{eq:derivative_of_f_check_explicit}
\bs{\ty} = \frac{\partial \widehat{f}}{\partial \bs{\ta}}(\bs{\ta}) =
\alpha_2(\bs{\ta}) \, (\bs{\ta}^T)^2 + \alpha_1(\bs{\ta}) \, \bs{\ta}^T + \alpha_0(\bs{\ta}) \, \bs{i}^T,
\end{equation}
\end{linenomath}
where the $\alpha_k$ are functions of the invariants of $\bs{\ta}$. Clearly, $\bs{\ty}$ commutes with $\bs{\ta}^T$ or, equivalently, $\bs{\ty}^T$ commutes with $\bs{\ta}$.

For this type of mixed tensor, Equation~\eqref{eq:obj_tensor_condition} has component expression
\begin{linenomath}
\begin{equation}
\label{eq:obj_comp_mixed_up_down_pre}
\bs{\ty} : (\bs{\mathcal{L}} \, \bs{\ta} + \bs{\ta} \, \bs{\mathcal{R}}) =
\ty_i{}^j \left( \mathcal{L}^i{}_k \, \ta^k{}_j + \ta^i{}_k \, \mathcal{R}^k{}_j \right) = 0,
\end{equation}
\end{linenomath}
where we see that tensors $\bs{\mathcal{L}}$ and $\bs{\mathcal{R}}$ \emph{must} be, like $\bs{\ta}$, valued in $[T\mathcal{S}]^1{}_1$.
%\footnote{\color{green}PN's comment: Why? {\color{purple}[Comment for PN: Because otherwise the indices cannot contract: we rephrased this sentence]}}.
Using the identity $\bs{\ty} : \bs{\mathcal{L}} \, \bs{\ta} = \tr(\bs{\ty}^T\bs{\mathcal{L}} \, \bs{\ta})$, the cyclic property of the trace, and the fact that $\bs{\ta}$ and $\bs{\ty}^T$ commute, we can write the first term in~\eqref{eq:obj_comp_mixed_up_down_pre} as
\begin{linenomath}
\begin{equation}
\bs{\ty} : (\bs{\mathcal{L}} \, \bs{\ta}) =
\tr(\bs{\ty}^T\bs{\mathcal{L}} \, \bs{\ta}) = 
\tr(\bs{\ta} \, \bs{\ty}^T\bs{\mathcal{L}}) = 
\tr(\bs{\ty}^T\bs{\ta} \, \bs{\mathcal{L}}) = 
\bs{\ty} : (\bs{\ta} \, \bs{\mathcal{L}}) =
\ty_i{}^j \, \ta^i{}_k \, \mathcal{L}^k{}_j.
\end{equation}
\end{linenomath}
Therefore, for all $\bs{\ta}$ and $\bs{\ty} = (\partial \widehat{f}/\partial \bs{\ta})(\bs{\ta})$,
\begin{linenomath}
\begin{equation}
\label{eq:obj_comp_mixed_up_down}
\bs{\ty} : (\bs{\mathcal{L}} \, \bs{\ta} + \bs{\ta} \, \bs{\mathcal{R}}) =
\bs{\ty} : (\bs{\ta} \, \bs{\mathcal{L}} + \bs{\ta} \, \bs{\mathcal{R}}) =
\bs{\ty} : [\bs{\ta} (\bs{\mathcal{L}} + \bs{\mathcal{R}})] =
\ty_i{}^j \, \ta^i{}_k \left( \mathcal{L}^k{}_j + \mathcal{R}^k{}_j \right) = 0.
\end{equation}
\end{linenomath}
This requires
\begin{linenomath}
\begin{equation}
\label{eq:obj_comp_mixed_up_down_condition}
\bs{\mathcal{L}} + \bs{\mathcal{R}} = \mathbf{O}
\qquad \Rightarrow \qquad
\bs{\mathcal{R}} = - \bs{\mathcal{L}}.
\end{equation}
\end{linenomath}
Comparing~\eqref{eq:obj_comp_mixed_up_down_condition} with~\eqref{eq:arbitrary_objective_rate}, we have that an objective rate of an ``up-down'' mixed tensor $\bs{\ta}$ such that condition~\eqref{eq:objective_rate_condition} is satisfied for any isotropic function of $\bs{\ta}$ must be in the form
\begin{linenomath}
\begin{align}
\label{eq:objective_rate_mixed_up-down}
\obj{\#}{\bs{\ta}}  = \obj{}{\bs{\ta}} - \bs{\mathcal{L}} \, \bs{\ta} + \bs{\ta} \, \bs{\mathcal{L}},
\qquad
\left[\obj{\#}{\bs{\ta}}\right]^i{}_j = \left[\obj{}{\bs{\ta}}\right]^i{}_j - \mathcal{L}^i{}_k \, \ta^k{}_j + \ta^i{}_k \, \mathcal{L}^k{}_j.
\end{align}
\end{linenomath}
As a ``safety check'', we can verify that~\eqref{eq:objective_rate_mixed_up-down} is identically satisfied for $\bs{\ta} = \bs{i}$. Indeed, since the substantial derivative and any corotational objective rate of the identity $\bs{i}$ must vanish (for the case of the identity, \emph{any} derivative must be zero), we have, identically,
\begin{linenomath}
\begin{align}
\label{eq:objective_rate_mixed_up-down_condition}
\obj{\#}{\,\bs{i}\,}  = \obj{}{\,\bs{i}\,} = \mathbf{0} \equiv - \bs{\mathcal{L}} \, \bs{i} + \bs{i} \, \bs{\mathcal{L}} = - \bs{\mathcal{L}} + \bs{\mathcal{L}}.
\end{align}
\end{linenomath}
%

%\footnote{\color{green}PN's comment: requirement or conclusion? {\color{purple}[Comment for PN: It is a requirement: now this has been made clear]}}
Now we impose that, for a symmetric $\bs{\ta}$, i.e., $\bs{\ta}^t = \bs{g}^{-1} \bs{\ta}^T \bs{g} = \bs{\ta}$ (see~\eqref{eq:symmetric_mixed_tensor}), the objective derivative $\obj{\#}{\bs{\ta}}$ must be symmetric. Therefore, we must have
\begin{linenomath}
\begin{align}
\label{eq:symmetric_mixed_up-down_obj}
\left[\obj{\#}{\bs{\ta}}\right]^t =
\left[\obj{}{\bs{\ta}} - \bs{\mathcal{L}} \, \bs{\ta} + \bs{\ta} \, \bs{\mathcal{L}}\right]^t =
\obj{}{\bs{\ta}} - \bs{\mathcal{L}} \, \bs{\ta} + \bs{\ta} \, \bs{\mathcal{L}} =
\obj{\#}{\bs{\ta}}.
\end{align}
\end{linenomath}
The metric transpose of the objective rate $\obj{\#}{\bs{\ta}}$ is
\begin{linenomath}
\begin{align}
\label{eq:metric_transpose_symmetric_mixed_up-down_obj}
\left[\obj{\#}{\bs{\ta}}\right]^t =
\left[\obj{}{\bs{\ta}} - \bs{\mathcal{L}} \, \bs{\ta} + \bs{\ta} \, \bs{\mathcal{L}}\right]^t =
\left[\obj{}{\bs{\ta}}\right]^t - \bs{\ta}^t \bs{\mathcal{L}}^t + \bs{\mathcal{L}}^t \bs{\ta}^t =
\obj{}{\bs{\ta}} - \bs{\ta} \, \bs{\mathcal{L}}^t + \bs{\mathcal{L}}^t \bs{\ta},
\end{align}
\end{linenomath}
where we used the symmetry of $\bs{\ta}$ and the symmetry of $\dot{\bs{\ta}} \equiv \obj{}{\bs{\ta}}$. The latter follows from the vanishing of the the substantial derivative $\dot{\bs{g}} \equiv \obj{}{\bs{g}} = [\mathrm{grad}\,\bs{g}] \, \bs{v} + \partial_t \bs{g}$ of the metric $\bs{g}$, as per~\eqref{eq:substantial_derivative_metric_tensor}, and the symmetry of $\bs{\ta}$, i.e.,
\begin{linenomath}
\begin{align}
\label{eq:symmetry_of_substantial_derivative_mixed_up-down_A}
\left[\obj{}{\bs{\ta}}\right]^t =
\bs{g}^{-1} \left[\obj{}{\bs{\ta}}\right]^T \bs{g} =
\bs{g}^{-1} \, \obj{}{\bs{\ta}^T} \, \bs{g} =
\obj{}{\bs{g}^{-1} \bs{\ta}^T \bs{g}} =
\obj{}{\bs{\ta}^t} =
\obj{}{\bs{\ta}}.
\end{align}
\end{linenomath}
Using~\eqref{eq:metric_transpose_symmetric_mixed_up-down_obj}, condition~\eqref{eq:symmetric_mixed_up-down_obj} becomes
\begin{linenomath}
\begin{align}
\label{eq:symmetric_mixed_up-down_obj_passage}
\left[\obj{\#}{\bs{\ta}}\right]^t =
\obj{}{\bs{\ta}} - \bs{\ta} \, \bs{\mathcal{L}}^t + \bs{\mathcal{L}}^t \bs{\ta} =
\obj{}{\bs{\ta}} - \bs{\mathcal{L}} \, \bs{\ta} + \bs{\ta} \, \bs{\mathcal{L}} =
\obj{\#}{\bs{\ta}},
\end{align}
\end{linenomath}
which further reduces to
%{\color{red}
%We shall now show that the symmetry of $\bs{\ta}$, i.e.,
%%
%\begin{linenomath}
%\begin{align}
%\label{eq:symmetric_mixed_up-down_A}
%\bs{\ta}^t=\bs{g}^{-1} \bs{\ta}^T\bs{g}=\bs{\ta},
%\end{align}
%\end{linenomath}
%%
%implies that the symmetric part of $\bs{\mathcal{L}}$ does \emph{not} feature in the rate~\eqref{eq:objective_rate_mixed_up-down}. Indeed, the symmetry of $\bs{\ta}$ must imply the symmetry of the objective rate $\obj{\#}{\bs{\ta}}$, i.e.,
%%
%\begin{linenomath}
%\begin{align}
%\label{eq:symmetric_mixed_up-down_obj}
%\obj{\#}{\bs{\ta}}{}^t = \bs{g}^{-1} \obj{\#}{\bs{\ta}}{}^T \bs{g} = \obj{\#}{\bs{\ta}}.
%\end{align}
%\end{linenomath}
%%
%Equation~\eqref{eq:symmetric_mixed_up-down_obj} can be written using~\eqref{eq:objective_rate_mixed_up-down} as
%%
%\begin{linenomath}
%\begin{align}
%\label{eq:symmetry_of_rate_mixed_up_down}
%\obj{\#}{\bs{\ta}}{}^t =
%\dot{\bs{\ta}}^t - \bs{\ta}^t\bs{\mathcal{L}}^t + \bs{\mathcal{L}}^t\bs{\ta}^t = \dot{\bs{\ta}} - \bs{\mathcal{L}} \, \bs{\ta} + \bs{\ta} \, \bs{\mathcal{L}} =
%\obj{\#}{\bs{\ta}}.
%\end{align}
%\end{linenomath}
%%
%Since $\bs{\ta}^t = \bs{\ta}$ and $\dot{\bs{\ta}}^t = \dot{\bs{\ta}}$, we obtain }
%
\begin{linenomath}
\begin{align}
\label{eq:condition_on_L_mixed_up-down}
\bs{\ta} \, (\bs{\mathcal{L}} + \bs{\mathcal{L}}^t) = (\bs{\mathcal{L}} + \bs{\mathcal{L}}^t) \, \bs{\ta},
\end{align}
\end{linenomath}
meaning that $\bs{\ta}$ and the symmetric part $\mathrm{sym}(\bs{\mathcal{L}}) = \tfrac{1}{2} \, (\bs{\mathcal{L}} + \bs{\mathcal{L}}^t)$ of $\bs{\mathcal{L}}$ \emph{commute}. This is true for an arbitrary symmetric tensor $\bs{\ta}$ if, and only if, the symmetric part of $\bs{\mathcal{L}}$ is \emph{spherical}, i.e., it equals the identity $\bs{i}$ multiplied by an arbitrary scalar $c$:
\begin{linenomath}
\begin{align}
\label{eq:condition_on_sym_L_mixed_up-down}
\mathrm{sym}(\bs{\mathcal{L}}) = \tfrac{1}{2} \, (\bs{\mathcal{L}} + \bs{\mathcal{L}}^t) = c\,\bs{i}.
\end{align}
\end{linenomath}
%
%\footnote{\color{green}PN's comment: this sentence is unclear ``This means the objective rate in~\eqref{eq:objective_rate_mixed_up-down} \emph{cannot depend} on the symmetric part of $\bs{\mathcal{L}}$'' {\color{purple}[Comment for PN: We now show the passage explicitly]}}
If this is the case, then the symmetric part $\mathrm{sym}(\bs{\mathcal{L}})$ cancels out in the objective rate~\eqref{eq:objective_rate_mixed_up-down}. Indeed, we have
\begin{linenomath}
\begin{align}
\label{eq:objective_rate_mixed_up-down_cancel_sym}
\obj{\#}{\bs{\ta}} =
\obj{}{\bs{\ta}} - \bs{\mathcal{L}} \, \bs{\ta} + \bs{\ta} \, \bs{\mathcal{L}}
& = 
\obj{}{\bs{\ta}} - \mathrm{sym}(\bs{\mathcal{L}}) \, \bs{\ta} + \bs{\ta} \, \mathrm{sym}(\bs{\mathcal{L}})
            - \mathrm{skew}(\bs{\mathcal{L}}) \, \bs{\ta} + \bs{\ta} \, \mathrm{skew}(\bs{\mathcal{L}})
                \nonumber\\
& =
\obj{}{\bs{\ta}} - c \, \bs{i} \, \bs{\ta} + \bs{\ta} \, c \, \bs{i}
            - \mathrm{skew}(\bs{\mathcal{L}}) \, \bs{\ta} + \bs{\ta} \, \mathrm{skew}(\bs{\mathcal{L}})
                \nonumber\\
& =
\obj{}{\bs{\ta}} - \mathrm{skew}(\bs{\mathcal{L}}) \, \bs{\ta} + \bs{\ta} \, \mathrm{skew}(\bs{\mathcal{L}}),
\end{align}
\end{linenomath}
and only the skew-symmetric part
\begin{linenomath}
\begin{align}
\label{eq:def_skew_L}
\bs{\Omega} = \mathrm{skew}(\bs{\mathcal{L}}) = \tfrac{1}{2} \, (\bs{\mathcal{L}} - \bs{\mathcal{L}}^t)
\end{align}
\end{linenomath}
features in the rate~\eqref{eq:objective_rate_mixed_up-down}. Therefore, the objective rate $\obj{\#}{\bs{\ta}}$ of Equation~\eqref{eq:objective_rate_mixed_up-down} is indeed corotational, can be denoted $\obj{\circ}{\bs{\ta}}$, and is expressed by
\begin{linenomath}
\begin{align}
\label{eq:corotational_rate_mixed_up-down}
\obj{\circ}{\bs{\ta}} = \obj{}{\bs{\ta}} - \bs{\Omega} \, \bs{\ta} + \bs{\ta} \, \bs{\Omega},
\end{align}
\end{linenomath}
which shows that an objective rate of a symmetric tensor $\bs{\ta}$ satisfies the scalar chain rule~\eqref{eq:objective_rate_condition} if, and only if, it is a corotational rate.

A very important result is that the corotational rate~\eqref{eq:corotational_rate_mixed_up-down} satisfies the product rule, i.e., for every symmetric mixed ``up-down'' second-order tensors $\bs{\ta}$ and $\bs{\tb}$ valued in $[T\mathcal{S}]^1{}_1$,
\begin{align}
\obj{\circ}{\bs{\ta} \, \bs{\tb}}
& = \obj{}{\bs{\ta}} \; \bs{\tb} + \bs{\ta} \, \obj{}{\bs{\tb}} - \bs{\Omega} \, \bs{\ta} \, \bs{\tb} + \bs{\ta}\bs{\tb} \, \bs{\Omega} \nonumber\\
& = \left[\obj{}{\bs{\ta}} - \bs{\Omega} \, \bs{\ta}\right] \, \bs{\tb} + \bs{\ta} \, \left[\obj{}{\bs{\tb}} + \bs{\tb} \, \bs{\Omega}\right] + \bs{\ta} \, \bs{\Omega} \, \bs{\tb} - \bs{\ta} \, \bs{\Omega} \, \bs{\tb} \nonumber\\
& = \left[\obj{}{\bs{\ta}} - \bs{\Omega} \, \bs{\ta} + \bs{\ta} \, \bs{\Omega}\right] \, \bs{\tb} + \bs{\ta} \, \left[\obj{}{\bs{\tb}} + \bs{\tb} \, \bs{\Omega} - \bs{\Omega} \, \bs{\tb}\right] \nonumber\\
& = \obj{\circ}{\bs{\ta}} \; \bs{\tb} + \bs{\ta} \; \obj{\circ}{\bs{\tb}},
\end{align}
where, in the second passage, we added and subtracted $\bs{\ta} \, \bs{\Omega} \, \bs{\tb}$.

\begin{remark}
\label{remark:Lie_derivative_mixed_up-down}
For any tensor $\mathbbs{A}$ of arbitrary order, the \emph{Lie derivative} can be defined as the push-forward of the time derivative of the pull-back of $\mathbbs{A}$ \citep{bonet2008nonlinear,federico2022truesdell}, i.e.,
\begin{linenomath}
\begin{equation}
L_{\bs{v}} \mathbbs{A} =
\phi_*[\partial_t (\phi^* \mathbbs{A})].
\end{equation}
\end{linenomath}
We note that the Lie derivative, which is well known to be objective, satisfies
\begin{linenomath}
\begin{align}
\label{eq:objective_rate_condition_generic_f}
\obj{\#}{\vartheta \, \bs{i}} =
\obj{}{\vartheta \, \bs{i}} =
\obj{}{\vartheta} \; \bs{i},
\end{align}
\end{linenomath}
for every scalar field $\vartheta(\no,t) : \mathscr{D} \subseteq \mathscr{S} \to \mathbb{R} : x \mapsto \vartheta(x,t)$. Equation~\eqref{eq:objective_rate_condition_generic_f} is formally equivalent to~\eqref{eq:objective_rate_condition}, and follows from the fact that the Lie derivative satisfies a full product rule, i.e., for any tensor fields $\mathbbs{A}$ and $\mathbbs{B}$ of any order, we have \citep{marsden1983mathematical}
\begin{linenomath}
\begin{equation}
\label{eq:Lie_product_rule}
L_{\bs{v}} [\mathbbs{A} \otimes \mathbbs{B}] =
[L_{\bs{v}} \mathbbs{A}] \otimes \mathbbs{B} + \mathbbs{A} \otimes [L_{\bs{v}} \mathbbs{B}].
\end{equation}
\end{linenomath}
For a mixed ``up-down'' second-order tensor, the Lie derivative is
\begin{linenomath}
\begin{equation}
\label{eq:Lie_derivative_mixed_up-down}
L_{\bs{v}} \bs{\ta} =
\phi_*[\partial_t (\phi^* \bs{\ta})] =
\obj{}{\bs{\ta}} - \bs{l} \, \bs{\ta} + \bs{\ta} \, \bs{l},
\end{equation}
\end{linenomath}
where $\bs{l} = \mathrm{grad}\,\bs{v}$ is the velocity gradient~\eqref{eq:velocity_gradient}. Since, for any scalar field $\vartheta$ and tensor field $\mathbbs{B}$, the tensor product reduces to the simple multiplication of $\vartheta$ by $\mathbbs{B}$, i.e., $\vartheta \otimes \mathbbs{B} \equiv \vartheta \, \mathbbs{B}$, the product rule~\eqref{eq:Lie_product_rule} implies
\begin{linenomath}
\begin{equation}
\label{eq:Lie_product_rule_scalar_times_identity}
L_{\bs{v}} [\vartheta \, \bs{i}] =
[L_{\bs{v}} \vartheta] \, \bs{i} + \vartheta \, [L_{\bs{v}} \bs{i}] =
[L_{\bs{v}} \vartheta] \, \bs{i} + \vartheta \, \bs{0} =
[L_{\bs{v}} \vartheta] \, \bs{i},
\end{equation}
\end{linenomath}
where we used the fact that the Lie derivative of the identity $\bs{i}$ is zero. Indeed, applying~\eqref{eq:Lie_derivative_mixed_up-down} to the identity tensor $\bs{i}$, we have
\begin{linenomath}
\begin{equation}
L_{\bs{v}} \bs{i} =
\phi_*[\partial_t (\phi^* \bs{i})] =
\obj{}{\,\bs{i}\,} - \bs{l} \, \bs{i} + \bs{i} \, \bs{l} =
\bs{0} - \bs{l} + \bs{l} =
\bs{0}.
\end{equation}
\end{linenomath}
Moreover, since the Lie derivative of \emph{any} scalar field $\vartheta$%\footnote{\color{green}PN's comment: Is the scalar function objective? {\color{purple}[Comment for PN: For the Lie derivative, it does not matter: this is valid \emph{for every} scalar function]}} is known to equal the substantial derivative \citep{marsden1983mathematical,federico2022truesdell}, we also have
\begin{linenomath}
\begin{equation}
\label{eq:Lie_derivative_scalar}
L_{\bs{v}} \vartheta = \dot{\vartheta} \equiv \obj{}{\vartheta}.
\end{equation}
\end{linenomath}
By virtue of~\eqref{eq:Lie_product_rule_scalar_times_identity} and~\eqref{eq:Lie_derivative_scalar}, the Lie derivative satisfies the condition~\eqref{eq:objective_rate_condition_generic_f}. However, when the generic scalar field $\vartheta$ is replaced by $f = \widehat{f}(\bs{\ta})$, it is easy to verify that the Lie derivative does \emph{not} satisfy condition~\eqref{eq:objective_rate_condition},%\footnote{\color{purple}Comment for PN: I fixed the reference here.}
which is only satisfied by \emph{corotational} rates. Indeed, for a mixed ``up-down'' tensor, the Lie derivative~\eqref{eq:Lie_derivative_mixed_up-down} seems to match the corotational objective rate~\eqref{eq:corotational_rate_mixed_up-down}, but the velocity gradient $\bs{l}$ is \emph{not} skew-symmetric, except for the uninteresting case of a rigid motion.
\end{remark}

\begin{remark}
For any tensor $\mathbbs{A}$ of arbitrary order, the \emph{Truesdell rate} can be defined as the forward Piola transform of the time derivative of the backward Piola transform of $\mathbbs{A}$ \citep{bonet2008nonlinear,federico2022truesdell}, i.e.,
\begin{linenomath}
\begin{equation}
\obj{\mathrm{Tru}}{\mathbbs{A}} =
J^{-1} \phi_*[\partial_t (J \, \phi^* \mathbbs{A})].
\end{equation}
\end{linenomath}
For the case of a mixed ``up-down'' tensor $\bs{\ta}$, the Truesdell rate is%\footnote{\color{green}PN's comment: Is this not a Lie derivative? {\color{purple}[Comment for PN: The Truesdell rate is \emph{not} a Lie derivative, but it is closely \emph{related} to the Lie derivative. \citet{marsden1983mathematical} show that it is related to the Lie derivative of $\bs{a} \otimes \bs{\mu}$, where $\bs{\mu}$ is the volume form, whose Lie derivative is precisely $L_{\bs{v}} \bs{\mu} = (\mathrm{div}\,\bs{v}) \, \bs{\mu}$.]}}
\begin{linenomath}
\begin{equation}
\obj{\mathrm{Tru}}{\bs{\ta}} =
J^{-1} \phi_*[\partial_t (J \, \phi^* \bs{\ta})] =
\obj{}{\bs{\ta}} - \bs{l} \, \bs{\ta} + \bs{\ta} \, \bs{l} + (\mathrm{div}\,\bs{v}) \, \bs{\ta},
\end{equation}
\end{linenomath}
where $\bs{l} = \mathrm{grad}\,\bs{v}$ is again the velocity gradient~\eqref{eq:velocity_gradient} and $\mathrm{div}\,\bs{v} = \mathrm{tr}(\mathrm{grad}\,\bs{v}) = \mathrm{tr}\,\bs{l} = v^a{}_{|a}$ is the divergence of the velocity $\bs{v}$. The Truesdell rate too is well known to be objective, but it does \emph{not} satisfy~\eqref{eq:objective_rate_condition}. Indeed, we have
\begin{linenomath}
\begin{align}
\label{eq:Truesdell_rate_of_a_scalar}
\obj{\mathrm{Tru}}{f \, \bs{i}} =
J^{-1} \phi_*[\partial_t (J \, \phi^* \bs{\ta})] & =
\obj{}{f \, \bs{i}} - f \, \bs{l} \, \bs{i} + f \, \bs{i} \, \bs{l} + (\mathrm{div}\,\bs{v}) \, \bs{i} =
\obj{}{f} \, \bs{i} - f \, \bs{l} + f \, \bs{l} + (\mathrm{div}\,\bs{v}) \, \bs{i} \nonumber\\ & =
\left[ \obj{}{f} + (\mathrm{div}\,\bs{v}) \right] \bs{i} \neq
\obj{}{f} \, \bs{i}.
\end{align}
\end{linenomath}
\end{remark}

\subsection{Case of contravariant tensors}
\label{sec:contravariant_tensors}

For the case of a contravariant tensor $\bs{\ta}$, we can apply the formula~\eqref{eq:corotational_rate_mixed_up-down} to the mixed ``up-down'' tensor $\bs{\ta} \, \bs{g}$, and obtain
\begin{linenomath}
\begin{align}
\label{eq:objective_rate_contravariant_pre}
\obj{\circ}{\bs{\ta} \, \bs{g}} = \obj{}{\bs{\ta} \, \bs{g}} - \bs{\Omega} \, \bs{\ta} \, \bs{g} + \bs{\ta} \, \bs{g} \, \bs{\Omega}.
\end{align}
\end{linenomath}
Since the substantial derivative $\dot{\bs{g}}$ of the metric tensor $\bs{g}$ vanishes identically, as per~\eqref{eq:substantial_derivative_metric_tensor}, we have, by multiplying the term $\bs{\ta} \, \bs{g} \, \bs{\Omega}$ by the identity $\bs{i} = \bs{g}^{-1} \bs{g}$ on the right,
\begin{linenomath}
\begin{align}
\label{eq:objective_rate_contravariant_mid}
\obj{\circ}{\bs{\ta} \, \bs{g}} =
\obj{}{\bs{\ta}} \; \bs{g} - \bs{\Omega} \, \bs{\ta} \, \bs{g} + \bs{\ta} \, \bs{g} \, \bs{\Omega} \, \bs{g}^{-1} \bs{g} =
\left[ \obj{}{\bs{\ta}} - \bs{\Omega} \, \bs{\ta} + \bs{\ta} \, \bs{g} \, \bs{\Omega} \, \bs{g}^{-1} \right] \bs{g},
\end{align}
\end{linenomath}
where we factorised $\bs{g}$ on the right in the right-hand side in the second passage. The expression in brackets in~\eqref{eq:objective_rate_contravariant_mid} is in the form~\eqref{eq:arbitrary_objective_rate}, and is therefore an objective rate. Moreover, since its characterising tensors are skew-symmetric and related to the \emph{same} skew-symmetric tensor $\bs{\Omega}$ it is the sought corotational rate of the contravariant tensor $\bs{\ta}$:
\begin{linenomath}
\begin{align}
\label{eq:corotational_rate_contravariant}
\obj{\circ}{\bs{\ta}} = \obj{}{\bs{\ta}} - \bs{\Omega} \, \bs{\ta} + \bs{\ta} \, \bs{g} \, \bs{\Omega} \, \bs{g}^{-1}.
\end{align}
\end{linenomath}
As a ``safety check'', we can verify that~\eqref{eq:corotational_rate_contravariant} is identically satisfied for the inverse metric tensor $\bs{g}^{-1}$. Indeed, the fact that the substantial derivative $\dot{\bs{g}}$ of the metric $\bs{g}$ vanishes implies that the substantial derivative $(\bs{g}^{-1})\,\dot{}$ of the inverse metric $\bs{g}^{-1}$ vanishes too, and so we have, identically,
\begin{linenomath}
\begin{align}
\label{eq:inverse_metric_corotational_rate}
\obj{\circ}{\bs{g}^{-1}} =
\obj{}{\bs{g}^{-1}} - \bs{\Omega} \, \bs{g}^{-1} + \bs{g}^{-1} \bs{g} \, \bs{\Omega} \, \bs{g}^{-1} =
- \bs{\Omega} \, \bs{g}^{-1} + \bs{\Omega} \, \bs{g}^{-1} = \bs{0},
\end{align}
\end{linenomath}
where we used $\bs{g}^{-1} \bs{g} = \bs{i}$.

The expression~\eqref{eq:corotational_rate_contravariant}, which involves the metric tensor $\bs{g}$, may not look particularly friendly. We could simplify it by noticing that, by virtue of the symmetry of the metric tensor and the definition~\eqref{eq:adjoint_and_transpose} of metric transpose, and the skew-symmetry of $\bs{\Omega}$, we can write
\begin{linenomath}
\begin{align}
\label{eq:towards_metric_transpose}
(\bs{g} \, \bs{\Omega} \, \bs{g}^{-1})^T = \bs{g}^{-1} \bs{\Omega}^T \, \bs{g} = \bs{\Omega}^t = - \bs{\Omega}
\qquad \Rightarrow \qquad
\bs{g} \, \bs{\Omega} \, \bs{g}^{-1} = - \bs{\Omega}^T.
\end{align}
\end{linenomath}
Therefore, the rate~\eqref{eq:corotational_rate_contravariant} can be written in the more friendly form
\begin{linenomath}
\begin{align}
\label{eq:objective_rate_contravariant_alt}
\obj{\circ}{\bs{\ta}} = \obj{}{\bs{\ta}} - \bs{\Omega} \, \bs{\ta} - \bs{\ta} \, \bs{\Omega}^T.
\end{align}
\end{linenomath}
However, we are \emph{not} allowed to replace the transpose $\bs{\Omega}^T$ with the negative $- \bs{\Omega}$, because it is the \emph{metric transpose} $\bs{\Omega}^t$ that equals the negative $- \bs{\Omega}$. So, there is a trade-off, and one has to choose what to renounce. We prefer to renounce visual simplicity, but to retain the signs as they are usually seen in the literature.

\begin{remark}
\label{remark:change_of_sign}
The expression~\eqref{eq:arbitrary_objective_rate_Meyers} proposed by \citet{meyers2000some} with plus signs for both $\bs{\mathcal{L}} \, \bs{\ta}$ and $\bs{\ta} \, \bs{\mathcal{R}}$ creates ``visual'' inconsistency with the formulae of, e.g., the Zaremba--Jaumann rate. Indeed, for a contravariant tensor, usually the Kirchhoff stress $\bs{\tau}$, the Zaremba--Jaumann rate reads
\begin{linenomath}
\begin{align}
\label{eq:Jaumann_rate_Kirchhoff}
\obj{\mathrm{ZJ}}{\bs{\tau}} = \obj{}{\bs{\tau}} - \bs{\mathfrak{w}} \, \bs{\tau} + \bs{\tau} \, \bs{g} \, \bs{\mathfrak{w}} \, \bs{g}^{-1},
\end{align}
\end{linenomath}
where $\bs{\mathfrak{w}} = \mathrm{skew}(\bs{l}) = \tfrac{1}{2}(\bs{l} + \bs{l}^t)$ is the (mixed) spin (or vorticity) tensor, defined in~\eqref{eq:vorticity}, with $\bs{\mathcal{L}} \equiv \bs{\mathfrak{w}}$ and $\bs{\mathcal{R}} = - \bs{g} \, \bs{\mathfrak{w}} \, \bs{g}^{-1} \equiv - \bs{g} \, \bs{\mathcal{L}} \, \bs{g}^{-1}$. This matches the general expression~\eqref{eq:arbitrary_objective_rate} that we proposed, with minus signs for the terms containing $\bs{\mathcal{L}}$ and $\bs{\mathcal{R}}$. This is why, although~\eqref{eq:arbitrary_objective_rate_Meyers} is certainly correct, we prefer to use~\eqref{eq:arbitrary_objective_rate}.
\end{remark}

\begin{remark}
\label{remark:Lie_derivative_contravariant}
For a contravariant second-order tensor, such as the Kirchhoff stress $\bs{\tau}$, the Lie derivative is
\begin{linenomath}
\begin{equation}
\label{eq:Lie_derivative_contravariant}
L_{\bs{v}} \bs{\tau} =
\phi_*[\partial_t (\phi^* \bs{\tau})]=
\obj{}{\bs{\tau}} - \bs{l} \, \bs{\tau} - \bs{\tau} \, \bs{l}^T,
\end{equation}
\end{linenomath}
where $\bs{l} = \mathrm{grad}\,\bs{v}$ is the velocity gradient~\eqref{eq:velocity_gradient}. As for the case of mixed ``up-down'' tensors seen in Remark~\ref{remark:Lie_derivative_mixed_up-down}, this seems to match the alternative form~\eqref{eq:objective_rate_contravariant_alt} of a corotational objective rate, but the velocity gradient $\bs{l}$ is \emph{not} skew-symmetric, except for the uninteresting case of a rigid motion.
\end{remark}

\subsection{Case of covariant tensors}
\label{sec:covariant_tensors}
For the case of a covariant tensor $\bs{\ta}$, we can apply the formula~\eqref{eq:corotational_rate_mixed_up-down} to the mixed ``up-down'' tensor $\bs{g}^{-1} \bs{\ta}$, and obtain
\begin{linenomath}
\begin{align}
\label{eq:objective_rate_covariant_pre}
\obj{\circ}{\bs{g}^{-1} \bs{\ta}} = \obj{}{\bs{g}^{-1} \bs{\ta}} - \bs{\Omega} \, \bs{g}^{-1} \bs{\ta} + \bs{g}^{-1} \bs{\ta} \, \bs{\Omega}.
\end{align}
\end{linenomath}
By virtue of the vanishing of the substantial derivative $\dot{\bs{g}} \equiv \obj{}{\bs{g}}$ of the metric tensor $\bs{g}$ (Equation~\eqref{eq:substantial_derivative_metric_tensor}), the substantial derivative $(\bs{g}^{-1})\dot{} \equiv \obj{}{\bs{g}^{-1}}$ of the inverse metric tensor $\bs{g}^{-1}$ vanishes too and we have, by multiplying the term $- \bs{\Omega} \, \bs{g}^{-1} \bs{\ta}$ by the identity $\bs{i} = \bs{g}^{-1} \bs{g}$ on the left,
\begin{linenomath}
\begin{align}
\label{eq:objective_rate_covariant_mid}
\obj{\circ}{\bs{g}^{-1} \bs{\ta}} =
\bs{g}^{-1} \, \obj{}{\bs{\ta}} - \bs{g}^{-1} \bs{g} \, \bs{\Omega} \, \bs{g}^{-1} \bs{\ta} + \bs{g}^{-1} \bs{\ta} \, \bs{\Omega} =
\bs{g}^{-1} \left[ \obj{}{\bs{\ta}} - \bs{g} \, \bs{\Omega} \, \bs{g}^{-1} \, \bs{\ta} + \bs{\ta} \, \bs{\Omega} \right],
\end{align}
\end{linenomath}
where we factorised $\bs{g}^{-1}$ on the left in the right-hand side in the second passage. Similarly to the case of contravariant tensors of Section~\ref{sec:contravariant_tensors}, the expression in brackets in~\eqref{eq:objective_rate_covariant_mid} is in the form~\eqref{eq:arbitrary_objective_rate}, and is therefore an objective rate. Moreover, since its characterising tensors are skew-symmetric and related to the \emph{same} skew-symmetric tensor $\bs{\Omega}$ it is the sought corotational rate of the covariant tensor $\bs{\ta}$:
\begin{linenomath}
\begin{align}
\label{eq:corotational_rate_covariant}
\obj{\circ}{\bs{\ta}} = \obj{}{\bs{\ta}} - \bs{g} \, \bs{\Omega} \, \bs{g}^{-1} \, \bs{\ta} + \bs{\ta} \, \bs{\Omega}.
\end{align}
\end{linenomath}
Again, as a ``safety check'', we can verify that~\eqref{eq:corotational_rate_covariant} is identically satisfied for the metric tensor $\bs{g}$. Indeed, since the substantial derivative $\dot{\bs{g}} \equiv \obj{}{\bs{g}}$ of the metric $\bs{g}$ vanishes, we have, identically,
\begin{linenomath}
\begin{align}
\label{eq:metric_corotational_rate}
\obj{\circ}{\bs{g}} =
\obj{}{\bs{g}} - \bs{g} \, \bs{\Omega} \, \bs{g}^{-1} \, \bs{g} + \bs{g} \, \bs{\Omega} = \bs{0},
\end{align}
\end{linenomath}
where we used $\bs{g}^{-1} \bs{g} = \bs{i}$.

Finally, using the relation~\eqref{eq:towards_metric_transpose}, we can also obtain the alternative form
\begin{linenomath}
\begin{align}
\label{eq:objective_rate_covariant_alt}
\obj{\circ}{\bs{\ta}} = \obj{}{\bs{\ta}} + \bs{\Omega}^T \bs{\ta} + \bs{\ta} \, \bs{\Omega}.
\end{align}
\end{linenomath}

\subsection{Case of mixed ``down-up'' tensors}
\label{sec:mixed_down-up_tensors}
We can obtain the case of mixed ``down-up'' tensors $\bs{\ta}$ from any of the previous cases. For instance, let us use the formula~\eqref{eq:corotational_rate_contravariant} for contravariant tensors, and apply it to the contravariant tensor $\bs{g}^{-1} \bs{\ta}$:
\begin{linenomath}
\begin{align}
\label{eq:objective_rate_mixed_down-up_pre}
\obj{\circ}{\bs{g}^{-1} \bs{\ta}} = \obj{}{\bs{g}^{-1} \bs{\ta}} - \bs{\Omega} \, \bs{g}^{-1} \bs{\ta} + \bs{g}^{-1} \bs{\ta} \, \bs{g} \, \bs{\Omega} \, \bs{g}^{-1}.
\end{align}
\end{linenomath}
Again, we exploit the vanishing of the substantial derivative $(\bs{g}^{-1})\dot{} \equiv \obj{}{\bs{g}^{-1}}$ of the inverse metric $\bs{g}^{-1}$, left-multiply the term $- \bs{\Omega} \, \bs{g}^{-1} \bs{\ta}$ by the identity $\bs{i} = \bs{g}^{-1} \bs{g}$, and obtain
\begin{linenomath}
\begin{align}
\label{eq:objective_rate_mixed_down-up_mid}
\obj{\circ}{\bs{g}^{-1} \bs{\ta}} =
\bs{g}^{-1} \, \obj{}{\bs{\ta}} - \bs{g}^{-1} \bs{g} \, \bs{\Omega} \, \bs{g}^{-1} \bs{\ta} + \bs{g}^{-1} \bs{\ta} \, \bs{g} \, \bs{\Omega} \, \bs{g}^{-1} =
\bs{g}^{-1} \left[ \obj{}{\bs{\ta}} - \bs{g} \, \bs{\Omega} \, \bs{g}^{-1} \bs{\ta} + \bs{\ta} \, \bs{g} \, \bs{\Omega} \, \bs{g}^{-1} \right],
\end{align}
\end{linenomath}
where we factorised $\bs{g}^{-1}$ on the left in the right-hand side in the second passage. As in the previous cases, the term in brackets is the sought corotational derivative of the mixed ``down-up'' tensor $\bs{\ta}$:
\begin{linenomath}
\begin{align}
\label{eq:corotational_rate_mixed_down-up}
\obj{\circ}{\bs{\ta}} = \obj{}{\bs{\ta}} - \bs{g} \, \bs{\Omega} \, \bs{g}^{-1} \bs{\ta} + \bs{\ta} \, \bs{g} \, \bs{\Omega} \, \bs{g}^{-1}.
\end{align}
\end{linenomath}
We could perform a safety check on the traspose identity $\bs{i}^T$, but this is quite straightforward.

Using again the relation~\eqref{eq:towards_metric_transpose}, we can also obtain the alternative form
\begin{linenomath}
\begin{align}
\label{eq:objective_rate_mixed_down-up_alt}
\obj{\circ}{\bs{\ta}} = \obj{}{\bs{\ta}} + \bs{\Omega}^T \bs{\ta} - \bs{\ta} \, \bs{\Omega}^T.
\end{align}
\end{linenomath}

\section{Summary}
The objective (pun intended) of this work was to provide a full covariant formalism for the establishment of corotational objective rates, thereby generalising the work by \citet{meyers2000some}. We showed that the invariance properties of these rates are completely clear \emph{only} if a fully covariant formalism is adopted, i.e., distinguishing among the four possibly types~\eqref{eq:four_types_second-order_vector_spaces} of second-order tensors.

For the four types of second-order symmetric tensors $\bs{\ta}$, the corotational objective rates of $\bs{\ta}$, i.e., the objective rates satisfying the condition~\eqref{eq:objective_rate_condition}, for any scalar-valued function $f$ of $\bs{\ta}$, are
\begin{linenomath}
\begin{subequations}
\label{eq:corotational_rate_four_types_second-order}
\begin{alignat}{7}
\tag{\ref{eq:corotational_rate_mixed_up-down}R}
& \text{mixed ``up-down''} \;
&& \bs{\ta} = \ta^i{}_j \, \bs{e}_i \otimes \bs{e}^j,
&& \qquad \obj{\circ}{\bs{\ta}}
&& = \obj{}{\bs{\ta}} - \bs{\Omega} \, \bs{\ta} + \bs{\ta} \, \bs{\Omega},
\\
\tag{\ref{eq:corotational_rate_mixed_down-up}R}
& \text{mixed ``down-up''} \;
&& \bs{\ta} = \ta_i{}^j \, \bs{e}^i \otimes \bs{e}_j, 
&& \qquad \obj{\circ}{\bs{\ta}}
&& = \obj{}{\bs{\ta}} - \bs{g} \, \bs{\Omega} \, \bs{g}^{-1} \bs{\ta} + \bs{\ta} \, \bs{g} \, \bs{\Omega} \, \bs{g}^{-1}
&& = \obj{}{\bs{\ta}} + \bs{\Omega}^T \bs{\ta} - \bs{\ta} \, \bs{\Omega}^T,
\\
\tag{\ref{eq:corotational_rate_contravariant}R}
& \text{contravariant} \;
&& \bs{\ta} = \ta^{ij} \, \bs{e}_i \otimes \bs{e}_j,
&& \qquad \obj{\circ}{\bs{\ta}}
&& = \obj{}{\bs{\ta}} - \bs{\Omega} \, \bs{\ta} + \bs{\ta} \, \bs{g} \, \bs{\Omega} \, \bs{g}^{-1}
&& = \obj{}{\bs{\ta}} - \bs{\Omega} \, \bs{\ta} - \bs{\ta} \, \bs{\Omega}^T,
\\
\tag{\ref{eq:corotational_rate_covariant}R}
& \text{covariant} \;
&& \bs{\ta} = \ta_{ij} \, \bs{e}^i \otimes \bs{e}^j,
&& \qquad  \obj{\circ}{\bs{\ta}}
&& = \obj{}{\bs{\ta}} - \bs{g} \, \bs{\Omega} \, \bs{g}^{-1} \bs{\ta} + \bs{\ta} \, \bs{\Omega}
&& = \obj{}{\bs{\ta}} + \bs{\Omega}^T \bs{\ta} + \bs{\ta} \, \bs{\Omega},
\end{alignat}
\end{subequations}
\end{linenomath}
where we also reported the alternative forms~\eqref{eq:objective_rate_mixed_down-up_alt} for mixed ``down-up'' tensor, \eqref{eq:objective_rate_contravariant_alt} for contravariant tensors and~\eqref{eq:objective_rate_covariant_alt} for contravariant tensors. We notice how corotational objective rates always have the same fundamental expressions for \emph{all four} types of second-order tensors, with the necessary adjustments to the indices, i.e., adjustments via the metric tensor $\bs{g}$ and inverse metric tensor $\bs{g}^{-1}$. The alternative expressions lose this form-invariance across the four types of tensors, but gain a simpler expression in terms of the \emph{algebraic} transpose $\bs{\Omega}^T$ of the skew-symmetric tensor $\bs{\Omega}$.

A fundamental novel result is that any corotational objective rate of the metric tensor $\bs{g}$ or its inverse $\bs{g}^{-1}$ \emph{vanishes identically}, as shown in Equations~\eqref{eq:inverse_metric_corotational_rate} and~\eqref{eq:metric_corotational_rate}. This is not true for other objective rates. For instance, the Lie derivative of the metric tensor $\bs{g}$ is twice the \emph{covariant} deformation rate $\bs{d} = \tfrac{1}{2} \, (\bs{g} \, \bs{l} + \bs{l}^T \bs{g})$ defined as the symmetric part of the covariant velocity gradient in Equation~\eqref{eq:covariant_deformation_rate} \citep{marsden1983mathematical}, i.e.,
\begin{linenomath}
\begin{align}
\label{eq:Lie_derivative_of_metric}
L_{\bs{v}} \bs{g} = 2 \, \bs{d}.
\end{align}
\end{linenomath}
This implies a \emph{lack of commutativity} between the Lie derivative and the operations of lowering and raising indices. It is precisely this lack of commutativity that allows to write the Zaremba--Jaumann rate as a \emph{linear combination of Lie derivatives}. In the typical example of the Zaremba--Jaumann rate of a contravariant tensor, such as the Kirchhoff stress $\bs{\tau}$, which we have reported in~\eqref{eq:Jaumann_rate_Kirchhoff}, we have \citep{hughes1977some, marsden1983mathematical, federico2025major}
\begin{linenomath}
\begin{align}
\label{eq:Jaumann_rate_as_a_Lie_derivative}
\obj{\mathrm{ZJ}}{\bs{\tau}} & =
\tfrac{1}{2} \left[ \bs{g}^{-1} L_{\bs{v}} (\bs{g} \, \bs{\tau}) + 
                    L_{\bs{v}} (\bs{\tau} \, \bs{g}) \, \bs{g}^{-1} \right]  \nonumber\\
                             & = \obj{}{\bs{\tau}} - \bs{g}^{-1} \bs{w} \, \bs{\tau} 
                                           + \bs{\tau} \, \bs{w} \, \bs{g}^{-1}
                               = \obj{}{\bs{\tau}} - \bs{\mathfrak{w}} \, \bs{\tau} 
                                           + \bs{\tau} \, \bs{g} \, \bs{\mathfrak{w}} \, \bs{g}^{-1},
\end{align}
\end{linenomath}
where $\bs{w} = \mathrm{skew}(\bs{l}^\flat) = \tfrac{1}{2} (\bs{g} \, \bs{l} + \bs{l}^T \bs{g}) \equiv \bs{g} \, \bs{\mathfrak{w}}$, defined in~\eqref{eq:covariant_vorticity}, is the covariant counterpart of the mixed spin tensor $\bs{\mathfrak{w}} = \tfrac{1}{2} (\bs{l} + \bs{l}^t)$ defined in~\eqref{eq:vorticity} and used in Equation~\eqref{eq:Jaumann_rate_Kirchhoff}. With a corotational objective rate, for which $\obj{\circ}{\bs{g}} = \bs{0}$ identically, a linear combination of rates such as~\eqref{eq:Jaumann_rate_as_a_Lie_derivative} does \emph{not} generate a new rate.

In conclusion, this work emphasised how the remarkable properties of corotational objective rates are independent of the \emph{type} of second-order tensor at hand. The first is the satisfaction of the scalar chain rule~\eqref{eq:objective_rate_condition}, already pointed out by \citet{meyers2000some}. The second, and novel one, is the vanishing of the corotational rate of the metric tensor, which, in turn, implies the commutativity of the rate with the operations of lowering and raising of indices, and guarantees the independence of constitutive formulations from the chosen tensorial representation. For instance, the Cauchy stress $\bs{\sigma}$ or the Kirchhoff stress $\bs{\tau}$ are considered to be \emph{contravariant} in the usual treatment of Continuum Mechanics, in which forces are considered to be \emph{vectors} \citep[e.g.,][]{truesdell1965non-linear, marsden1983mathematical}, but \emph{mixed ``down-up''} in the approach of Analytical Mechanics to Continuum Mechanics, in which forces are considered to be \emph{covectors} \citep[e.g.,][]{hill1951hamilton, eshelby1975elastic, epstein2010geometrical, federico2019eshelby}. Compare:
\begin{linenomath}
\begin{subequations}
\begin{alignat}{9}
&& \text{standard Continuum Mechanics:}   \quad  &&   t^i & = \sigma^{ij} \, n_j, \\
&& \text{analytical Continuum Mechanics:} \quad  &&   t_i & = \sigma_i{}^j \, n_j.
\end{alignat}
\end{subequations}
\end{linenomath}
Clearly, the two possible forms of the Cauchy stress are related by an index lowering operation, but this does \emph{not} affect a corotational rate, while it \emph{would} affect other objective rates, such as the Lie derivative.

We conclude by reporting two statements made by \citet{truesdell1965non-linear} in regards to stress rates, with comments in square brackets:
\begin{quote}
The fluxes $\mathring{\bs{T}}$ [i.e., the Zaremba-Jaumann rate of the stress] and $\overset{\scalebox{0.4}{~$\triangle$}}{\bs{T}}$ [i.e., the Lie derivative of the stress] are but two of the infinitely many possible invariant time fluxes that may be used. Clearly the properties of a material are \emph{independent of the choice of flux} [i.e., of the chosen rate], which, like the choice of a measure of strain is \emph{absolutely immaterial}. Before the invariance to be required of constitutive equations was fully understood, there was some discussion of the point among the major theorists, but it has ceased. Thus we leave intentionally uncited the blossoming literature on invariant time fluxes subjected to various arbitrary requirements \citep[][p.~97]{truesdell1965non-linear}.
\end{quote}
\begin{quote}
[...] various such stress rates have been used in the literature [...]. Despite claims and whole papers to the contrary, any advantage claimed for one such rate over another is pure illusion \citep[][p.~404]{truesdell1965non-linear}.
\end{quote}
We partially disagree. Indeed, every hyperelastic law can be consistently expressed with any stress rate. On the other hand, specific constitutive properties of the stress rate may not induce corresponding constitutive properties for the stress-strain law. Therefore, the results obtained in this work provide further support to the necessity of only using corotational rates for modelling purposes in Continuum Mechanics.%\footnote{\color{green}PN's comment: Add last sentence of new abstract {\color{purple}[Comment for PN: Done, with some minor rephrasing]}}

\section*{Acknowledgements}
This work has been supported in part by the Natural Sciences and Engineering Research Council of Canada, through the NSERC Postdoctoral Research Award Programme [MA], and the NSERC Discovery Programme, grant number RGPIN-2024-04247 [SF].

\section*{Disclaimer}
This work has been prepared in the old-fashioned manner: no use whatsoever has been made of artificial intelligence.

\bibliographystyle{apalike}

\bibliography{ANF_BibTeX.bib}

\end{document}